\documentclass[12pt,a4paper]{article}
\usepackage{graphicx} 
\usepackage[margin=1in]{geometry}
\usepackage{setspace}
\usepackage{authblk}
\usepackage{booktabs}
\usepackage{rotating,tabularx}
\usepackage{amsthm}
\usepackage{hyperref}
\usepackage{amssymb}
\usepackage{amsmath}
\usepackage{tablefootnote}
\usepackage{tikz}
\usetikzlibrary{decorations.pathreplacing}
\newcommand{\Prop}{\mathsf{Prop}}

\newcommand{\marginnote}[1]{\marginpar{\raggedright\tiny{#1}}} 
\newcommand{\val}[1]{[\![{#1}]\!]}

\newcommand{\bel}{\mathsf{bel}}
\newcommand{\pl}{\mathsf{pl}}

\newcommand{\sw}[1]{\textsf{SW}({#1})}
\usetikzlibrary{positioning}
\title{Cheap talk games with Dempster-Shafer priors}

\author[1]{Willem Conradie}
\author[2]{Krishna B.~Manoorkar}
\author[3,4,5,8]{Alessandra Palmigiano}
\author[6,7]{Nachoem M.~Wijnberg}

\affil[1]{School of Mathematics, University of the Witwatersrand,
Johannesburg, South Africa}

\affil[2]{Institute of Computer Science, Czech Academy of Sciences,
Prague, Czechia}

\affil[3]{School of Business and Economics, Vrije Universiteit Amsterdam,
Amsterdam, the Netherlands}

\affil[4]{Department of Mathematics, University of Latvia,
Riga, Latvia}

\affil[5]{Academy of Computer Science and Software Engineering,
University of Johannesburg, Johannesburg, South Africa}

\affil[6]{Amsterdam Business School, University of Amsterdam,
Amsterdam, the Netherlands}

\affil[7]{College of Business and Economics,
University of Johannesburg, Johannesburg, South Africa}

\affil[8]{IIIA-CSIC and ICREA, Barcelona, Spain}

\newtheorem{example}{Example}
\newtheorem{lemma}{Lemma}
\newtheorem{proposition}{Proposition}
\newtheorem{remark}{Remark}
\newtheorem{corollary}{Corollary}
\newtheorem{definition}{Definition}
\begin{document}

\maketitle


\newpage
\begin{abstract}
We study strategic communication under ambiguity that cannot be adequately represented by a single additive probability distribution. Standard cheap-talk and persuasion models rely on probabilistic beliefs, limiting their ability to capture epistemic uncertainty arising from incomplete or imprecise information and uncertainty about how agents interpret information and choose strategies. We introduce a cheap-talk framework in which agents' priors are represented by Dempster-Shafer mass functions, allowing belief mass to be assigned to sets of states. This provides a unified representation of uncertainty about both the state of the world and other players' beliefs, types, or strategies.

We characterize optimal communication strategies under three approaches to ambiguity resolution: neutral (pignistic), robust (worst-case), and optimistic (best-case). Extending the framework to asymmetric priors yields novel communication phenomena, including selective truthful revelation, credibility discounting, and strategic incentives for detectable lying. Our results show how non-additive and higher-order uncertainty can fundamentally alter the precision, credibility, and strategic value of communication.
\end{abstract}

\noindent\textbf{Keywords:}
Cheap talk games; Dempster-Shafer theory; strategic communication;
ambiguity; non-additive beliefs

\smallskip
\noindent\textbf{JEL Classification:} C72, D81, D82, D83

\section{Introduction}
\label{sec:introduction}

This paper studies strategic communication in situations in which a sender attempts to influence a receiver's beliefs or actions through information transmission \cite{spence1978job, crawford1982strategic, kamenica2011bayesian}. One of the standard frameworks for analysing such situations is \emph{cheap talk} \cite{crawford1982strategic}, in which communication is costless, non-binding, and non-verifiable. In a cheap-talk game, the sender privately observes the state of the world and chooses a message after observing that state, but cannot commit ex ante to a particular state-dependent communication strategy. The receiver then interprets the message and chooses an action. The informativeness of communication depends on the players' incentives and beliefs, as well as on how the receiver interprets the information conveyed by the sender.

In standard probabilistic models of cheap talk, the receiver forms Bayesian beliefs about the state, based on the observed message and the sender's incentives. Depending on the degree of preference alignment between the players, equilibrium communication may range from informative partitions of the state space to uninformative babbling equilibria \cite{crawford1982strategic}. A related but distinct framework is \emph{Bayesian persuasion} \cite{kamenica2011bayesian}, in which the sender commits ex ante to a signaling scheme before the state is realized. This commitment allows the sender to determine how information is disclosed across states, and to influence the receiver's posterior beliefs. Although cheap talk and Bayesian persuasion differ in the sender's ability to commit, their standard formulations rely on additive probabilities to represent uncertainty about the state.

An important challenge in strategic communication is that uncertainty need not take the form of a well-defined (additive) probability distribution. In many  environments relevant to economics, the available evidence is incomplete, imprecise,  conflicting, or ambiguous, making it difficult to justify precise probabilistic assignments for every possible state of the world  given that the decision-maker does not have sufficient information to specify a unique additive probability distribution with confidence. Moreover, these aspects  may coexist, and hence some events can be assigned meaningful probabilities while other aspects of the situation remain unresolved.

Strategic communication also introduces a second, distinct source of uncertainty. A sender may be uncertain not only about the state of the world, but also about the receiver's beliefs, type, cognitive attitude, the  extent to which they trust the sender, and  the reliability of the communication channel. For instance, the sender may not know how the receiver resolves ambiguity, or how the receiver's beliefs influence their response. A probabilistic treatment of this kind of uncertainty 
necessarily conflates evidence supporting a specific state with uncertainty that leaves multiple states possible.

To illustrate this point, consider a job candidate (referred to as the \emph{Sender} $S$) seeking a managerial position at a firm, where the hiring manager acts as the \emph{Receiver} $R$. The sender wants to convince  $R$ that they can be trusted with unsupervised operational responsibilities. Having overheard a reference check in which their previous employer described them as ``difficult to manage,'' $S$ knows that $R$ may be cautious. However, $R$ is uncertain whether the assessment is accurate, or instead reflects an overly rigid or micromanaging former employer. The expression ``difficult to manage'' is inherently open to interpretation, and is hence ambiguous, and $S$ may be uncertain about how $R$ will interpret the message and resolve the ambiguity in their initial assessment. When meeting $R$, $S$ offers a cheap-talk message intended to counteract the potential harm of the reference: \emph{``I prioritize team alignment, strict adherence to protocol, and smooth execution.''}  

Suppose that $R$ assigns likelihood $0.5$ to the previous employer's assessment being accurate and $0.5$ to the previous employer's assessment being biased by the previous employer's  being too rigid.  Let us  try to give a probabilistic representation of  $R$'s uncertainty about $S$ being difficult to manage. If the assessment is accurate, $R$ can safely conclude that $S$ is difficult to manage, and hence 
assign probability $0.5$ to the state in which $S$ is difficult to manage.
However,  if the previous employer is not accurate, $R$ cannot come to any conclusion about $S$ being difficult to manage or not, and hence $R$ 
 does not have enough information to determine how the remaining $0.5$ probability should be distributed onto the two states. This remaining probability is typically distributed equally between two states, leading to the probability distribution which assigns probability $0.75$ and $0.25$ to the states in which $S$ is difficult to manage and not difficult to manage, respectively.  The resulting distribution thus conveys a degree of probabilistic precision that $R$'s information may not justify. In particular, it suggests that $S$ is three times as likely to be difficult to manage as not, even though $R$ cannot unambiguously determine how the unresolved portion of their assessment should be allocated. 

\begin{figure}[htbp]
\centering
\begin{tikzpicture}[
  x=2.5cm, y=1.15cm,
  every node/.style={font=\small}
]

\fill[blue!12] (0,1) rectangle (1,2);
\fill[red!7] (1,1) rectangle (2,2);
\fill[orange!12] (0,0) rectangle (1,1);
\fill[orange!12] (1,0) rectangle (2,1);

\draw[thick] (0,0) rectangle (2,2);
\draw[thick] (1,1) -- (1,2);
\draw[thick] (0,1) -- (2,1);

\node at (0.5,2.25) {\textbf{$p$}};
\node at (1.5,2.25) {\textbf{$\neg p$}};

\node[anchor=east] at (-0.12,1.5) {\textbf{$q$}};
\node[anchor=east] at (-0.12,0.5) {\textbf{$\neg q$}};

\node at (0.5,1.5) {$w_1:\;0.5$};
\node[align=center] at (1.5,1.5)
  {$w_2:\;0$\\[-1mm]
   {\scriptsize\color{red!75!black}$\times$ Inconsistent}};

\node at (0.5,0.5) {$w_3$};
\node at (1.5,0.5) {$w_4$};

\draw[decorate,decoration={brace,amplitude=6pt,mirror}]
  (0,-0.05) -- (2,-0.05);

\node at (1,-0.48) {$0.5$};

\end{tikzpicture}

\caption{The four possible states determined by propositions $p$ and $q$,
where $p$ denotes that `$S$ is difficult to manage' and $q$ denotes
that `$S$'s previous employer's assessment is accurate'. State $w_2$
is inconsistent with the assessment, while the mass $0.5$ assigned
to $\{w_3,w_4\}$ represents unresolved uncertainty when the
assessment is inaccurate.}
\label{fig:four-states}
\end{figure}
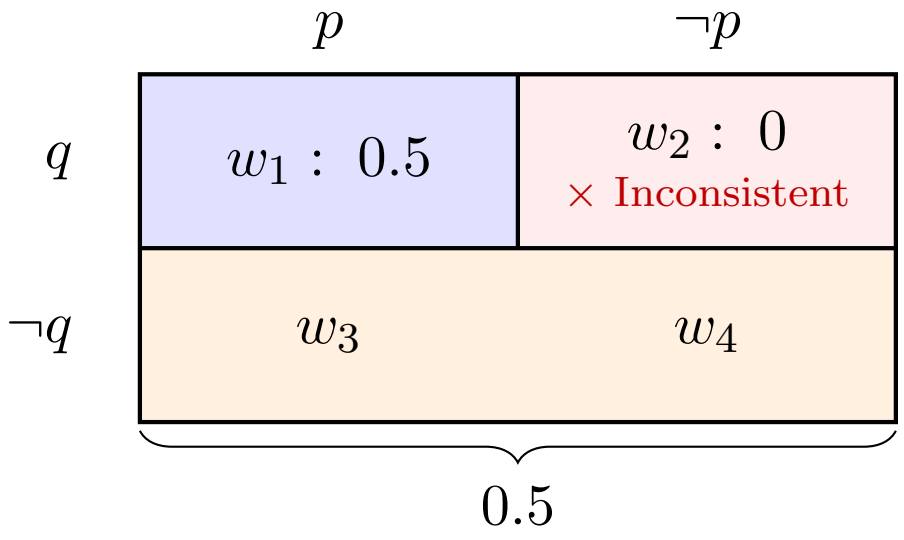

Dempster-Shafer theory \cite{dempster1967upper, shafer1976mathematical} provides a different way to represent $R$'s uncertainty which does not conflate lack of evidence supporting certain facts with equal likelihood of them being true or false. Rather than with additive probability functions, Dempster-Shafer theory represents uncertainty with Dempster-Shafer mass functions which allows us to assign likelihood to a set of possible states directly. In this example, $R$'s uncertainty can be represented by  Dempster-Shafer mass function $m$ given by 

\[
m(\{w_1\})=0.5 \quad m(\{w_3, w_4\})=0.5 \quad m(Z) =0
\]
for any other $Z \subseteq \{w_1, w_2, w_3, w_4\}$ (see Figure \ref{fig:four-states}).

This representation of $R$'s uncertainty allows us to capture
$R$'s different possible cognitive attitudes. For instance, a
cautious $R$ may assign the unresolved likelihood mass entirely
to the state $w_3$, treating $S$'s assurances with skepticism.
This leads to probability $1$ being assigned to $S$ being
difficult to manage. A neutral $R$ may distribute the unresolved mass
equally between the two states $w_3$ and $w_4$, yielding
probabilities of $0.25$ for cooperation and $0.75$ for
disruption. An optimistic $R$ may instead assign the unresolved
mass entirely to the state $w_4$, giving probability $0.5$ to
each possibility. Thus, different cognitive attitudes of the
receiver lead to different assessments of the uncertainty
surrounding $S$'s message and, consequently, of the risk
associated with $S$ being difficult to manage. Dempster-Shafer theory
allows us to formalize these different cognitive attitudes in
a unified framework using the notion of \emph{specialization}
(Section~\ref{sec:preliminaries}).

The receiver's uncertainty discussed above gives rise to a second level of uncertainty for the sender. Indeed, the sender's communication problem depends not only on their actual characteristics, but also on the receiver's cognitive attitude, which determines how the receiver resolves the uncertainty represented by the initial mass function. The sender, however, may be uncertain about which attitude the receiver adopts. Dempster–Shafer theory provides a principled framework for formalizing the sender's decision problem. In particular, it allows us to mathematically represent the set of possible cognitive attitudes that the sender needs to consider when making communication decisions.

This paper introduces a general framework of cheap talk under non-additive beliefs by representing agents' priors using Dempster-Shafer mass functions. The DS framework allows us to provide a unified representation of two types of uncertainty: uncertainty about the \emph{state of the world} and uncertainty about the \emph{beliefs, types, or strategies of other players}.

 Within this framework, the sender observes the true state of the world and communicates with a receiver who must form a belief about it. The sender's objective is to persuade the receiver that the true state lies within a particular \emph{winning set}, while the receiver seeks to identify the true state as accurately as possible: formally, the receiver outputs a probability distribution over the set of possible states, and the payoffs of both players depend on (i) the value this distribution assigns to the sender's winning set and (ii) the true state itself.

The receiver's best strategy depends on how they resolve the uncertainty implied by their Dempster-Shafer prior, i.e.~how they select a probability distribution consistent with it. Formally, the receiver chooses a \emph{specialization matrix} (Section~\ref{sec:preliminaries}) which encodes the agent's subjective resolution of ambiguity that redistributes the mass assigned to sets among their elements. The sender does not know which specialization matrix the receiver will choose, so the sender's optimal messaging strategy depends on how they deal with this second level of uncertainty. We analyze three cases, corresponding to the neutral, worst-case, and best-case scenarios for the sender:
\begin{enumerate}
\item \textbf{Pignistic approach:} the sender assumes the receiver redistributes the mass assigned to each set uniformly across its elements.
\item \textbf{Robust approach:} the sender assumes the receiver chooses the \emph{worst-case} probability distribution consistent with the mass function.
\item \textbf{Optimistic approach:} the sender assumes the receiver chooses the \emph{best-case} probability distribution consistent with the mass function.
\end{enumerate}

The present framework highlights several key features of strategic communication:
\begin{itemize}

\item \textbf{Strategic revelation of information.}
Example \ref{ex:ashwatthama} presents a situation in which  even an honest sender can exploit the receiver’s prior beliefs by selectively revealing information in a way that advances persuasive goals. Truthful communication need not be neutral: the sender can choose which truthful statements to make so as to steer posterior beliefs in a desired direction.

\item \textbf{Discounting and credibility.}
As shown in Example \ref{ex:discounting}, the sender’s optimal strategy might depend on the receiver’s discounting factor (i.e., the degree of trust placed in the message). When messages are highly trusted, the sender  adopts a bolder strategy and might send signals that are unlikely under the receiver’s prior. When trust is low, the sender's best strategy is to communicate more conservatively, choosing messages aligned with prior beliefs. Section \ref{ssec:uncertain discounting factor} further shows that the persuasive impact of communication increases with the discounting factor.

\item \textbf{Strategic lying to be caught.}
In Example \ref{ex:king-david}, the sender deliberately tells easily detectable lies in order to mislead the receiver about the sender’s broader strategic objectives. By sacrificing credibility in some dimensions, the sender creates room for other, more consequential deceptions. The example also illustrates how {\em higher-order knowledge}—i.e.~what the receiver knows about the sender’s knowledge of the receiver—affects the receiver’s ability to infer the true state from observed messages.
\end{itemize}

\paragraph{Structure of the paper.}
The remainder of the paper is organized as follows. Section~\ref{sec:preliminaries} reviews necessary background on cheap talk games and Dempster-Shafer theory. In Section~\ref{sec:Basic cheap talk game with Dempster-Shafer priors} we introduce our basic game-theoretic framework, discuss several illustrative scenarios, and characterize players' optimal strategies and resulting equilibria. Section~\ref{sec:Asymmetric priors} extends the analysis to settings in which players have mismatched Dempster-Shafer priors. Section~\ref{sec:related work} discusses the related work. Finally, Section~\ref{sec:conclusions} concludes and outlines directions for future research.

\section{Preliminaries}\label{sec:preliminaries}
In this section, we review the preliminaries of cheap talk games and Dempster-Shafer theory and establish the notation used throughout the paper.

\subsection{Cheap talk games}
A \emph{cheap talk game} is a strategic communication model in which a \emph{sender} observes a private state of the world and sends a costless, non-binding message to a \emph{receiver}, who then takes an action. For any set $X$, let $\Delta(X)$ denote the set of all probability distributions on $X$. Formally, a standard cheap talk game consists of:

\begin{itemize}
    \item A finite set of states $\Theta$ and a prior probability distribution $\pi \in \Delta(\Theta)$ over states.
    \item A sender $S$ who observes the true state $\theta \in \Theta$ and chooses a message $m$ from a message space $M$.
    \item A receiver $R$ who observes the message $m$ and chooses an action $a$ from an action space $A$.
    \item Payoff functions $u_S(\theta, a)$ and $u_R(\theta, a)$ specifying the sender's and receiver's preferences over states and actions.
\end{itemize}

In a \emph{Bayesian Nash equilibrium} of this game, the sender chooses a messaging strategy $\sigma_S: \Theta \to \Delta(M)$, and the receiver chooses an action strategy $\sigma_R: M \to \Delta(A)$, such that:

\begin{enumerate}
    \item Given the receiver's strategy $\sigma_R$, the sender's strategy $\sigma_S$ maximizes expected payoff for each state $\theta$.
    \item Given the sender's strategy $\sigma_S$, the receiver's strategy $\sigma_R$ maximizes expected payoff conditional on each observed message $m$, using Bayesian updating.
\end{enumerate}

Equilibria of cheap talk games can vary in informativeness. In \emph{babbling equilibria}, messages convey no information about the state, whereas in \emph{partitional equilibria}, the sender's messages partition the state space, allowing the receiver to infer coarse information. The degree of informativeness depends on the alignment of sender and receiver preferences \cite{crawford1982strategic}.
In this paper, we focus on a particular case of cheap talk games in which the sender has a designated \emph{winning set} $W \subseteq \Theta$, and the receiver chooses a probability distribution $p \in \Delta(\Theta)$ over states rather than a single action. Payoffs are defined as:
\begin{itemize}
    \item Sender payoff: $u_S(p) = p(W) = \sum_{\theta \in W} p(\theta)$.
    \item Receiver payoff: $u_R(p, \theta) = p(\theta)$, representing the probability assigned to the true state.
\end{itemize}

This setup simplifies the standard framework while capturing the essential strategic trade-offs. In particular, the sender seeks to maximize the probability mass assigned to their winning set, while the receiver seeks to form an accurate belief over the true state. In Section \ref{sec:Basic cheap talk game with Dempster-Shafer priors} we extend this framework to allow for \emph{non-additive beliefs} and ambiguity in both sender and receiver perspectives, using Dempster-Shafer mass functions.

\subsection{Dempster-Shafer theory}
\label{ssec:dempster-shafer}

Dempster-Shafer theory (DST) represents uncertainty by assigning \emph{mass functions} to subsets of a state space, rather than assigning a single probability to each state. This allows modeling uncertainty and lack of information more generally.

Let $X$ be a finite set. A \emph{mass function} (or basic probability assignment) on $X$ is a map
$m: \mathcal{P}(X) \to [0,1]$ such that
\[
m(\emptyset) = 0 \quad \text{and} \quad \sum_{A \subseteq X} m(A) = 1.
\]
Any subset $A \subseteq X$ with $m(A)>0$ is called a \emph{focal element}. For any $Y \subseteq X$, we use $\mathbf{1}_Y$ to denote the mass functions which assigns mass $1$ to $Y$ and $0$ to any other $Z \subseteq X$.

\begin{definition}[Belief and Plausibility Functions]
Given a mass function $m$, the associated \emph{belief function} $\bel_m: \mathcal{P}(X)\to [0,1]$ and \emph{plausibility function} $\pl_m: \mathcal{P}(X)\to [0,1]$ are defined for every $A \subseteq X$ as
\[
\bel_m(A) := \sum_{B \subseteq A} m(B), \qquad
\pl_m(A) := \sum_{B \cap A \neq \emptyset} m(B) = 1 - \bel_m(A^c), 
\]
where  for any set $A$, $A^c$ denotes the complement of $A$. 
Belief and plausibility are thus derived from the underlying mass function and satisfy $\bel_m(A) \leq \pl_m(A)$ for all $A \subseteq X$.
\end{definition}

\paragraph{Dempster's Combination Rule.} 
DST allows combining two independent sources of evidence, represented by mass functions $m_1$ and $m_2$ on the same set $X$, using \emph{Dempster's rule of combination} \cite{dempster1967upper, shafer1976mathematical}:
\[
(m_1 \oplus m_2)(C) := \frac{\sum_{A \cap B = C} m_1(A)\, m_2(B)}{1 - conflict(m_1,m_2)}, \quad \forall C \subseteq X,\, C \neq \emptyset,
\]
where the $conflict(m_1,m_2)$   measures the total mass assigned to conflicting evidence:
\[
conflict(m_1,m_2) := \sum_{A \cap B = \emptyset} m_1(A)\, m_2(B).
\]
The combined mass function $(m_1 \oplus m_2)$ redistributes the non-conflicting mass proportionally among the intersections of focal elements, while the conflicting mass $K$ is normalized out.  

In our setting, this rule provides a formal way for a receiver to update a prior mass function with evidence coming from the sender's message.

\paragraph{Pignistic Transformation.} 
To make decisions, a mass function can be converted into a probability distribution via the \emph{pignistic transform} \cite{smets2002decision, smets1994transferable}. Formally, for a mass function $m$ on a finite set $X$, the pignistic transform $\mathrm{bet}_P(m): X \to [0,1]$ is defined for each $x \in X$ as
\[
\mathrm{bet}_P(m)(x) := \sum_{x \in A \subseteq X} \frac{m(A)}{|A|}.
\]

The pignistic transform provides a single additive probability distribution that can be used for expected-utility decision-making under uncertainty. In particular, when a decision-maker seeks to maximize expected payoff, the pignistic transform allows them to treat the non-additive mass function as if it were a conventional probability distribution over states.

\paragraph{Specialization Matrices and Specialization Ordering.}
Following \cite{smets1994transferable}, DST allows for \emph{redistribution} of mass from sets to subsets when new evidence arrives. Let $m$ be a mass function on $X$. A \emph{specialization matrix} $S$ is a collection of coefficients $S(A,B) \in [0,1]$ for all $A,B \subseteq X$ such that
\begin{itemize}
    \item $S(A,B) > 0 \implies B \subseteq A$ and $B \neq \emptyset$,
    \item $\sum_{B \subseteq X} S(A,B) = 1$ for each $A \subseteq X$.
\end{itemize}
Any such $S$ defines a new mass function
\[
(m \cdot S)(B) := \sum_{A \subseteq X} S(A,B)\, m(A), \quad \forall B \subseteq X.
\]

For any set $X$, we let $\mathsf{Matr}(X)$  denote the set of all specialization matrices on $X$.

\begin{remark}\label{rem:specialization combination pignistic} Pignistic transformation can be seen as a specialization for a particular specialization matrix, which distributes mass into its elements uniformly. 
\end{remark}

Mass functions can be partially ordered by \emph{specialization}: for two mass functions $m_1, m_2$ on $X$, we write $m_1 \leq m_2$ if there exists a specialization matrix $S$ such that $m_1 = m_2 \cdot S$. This order captures the idea that $m_1$ is \emph{more specific} than $m_2$.  

\begin{lemma}\label{lemma: mu is in between}
For any   mass function $m$  on $X$, any   specialization matrix $S$, and any $W \subseteq X$,
\[
\bel_m(W) \leq \bel_{m \cdot S}(W) \leq \pl_m(W).
\]
Moreover, both bounds can be attained by an appropriate choice of $S$.
\end{lemma}

As already discussed in the introduction, using Dempster-Shafer mass functions to model priors instead of probability distributions allows us to model uncertainty in cheap talk games in two ways: (i) the receiver may hold a mass function as a non-additive prior over states, and (ii) the sender may hold a mass function representing higher-order uncertainty about the receiver’s resolution of ambiguous evidence. Later, the mass functions can be converted into actionable probability distributions (e.g., via the pignistic transform) for decision-making. 

\section{Basic cheap talk game with Dempster-Shafer priors}\label{sec:Basic cheap talk game with Dempster-Shafer priors}
In this section, we define the game-theoretic framework for cheap talk games with a common Dempster-Shafer prior and analyze the best strategies of two players  in such games.

\subsection{The game-theoretic set-up}\label{ssec:game theoretic setup}
In this section, we define the basic set-up of cheap talk game with Dempster-Shafer prior. Let $X$ be the set of states and $x_0 \in X$ the true state. We use $A$ and $B$ to denote the sender and the receiver, respectively. Let $W_A \subseteq X$ be $A$'s winning set, which, unless stated otherwise, we assume to be not known to $B$. $A$'s goal is to persuade $B$ that  $x_0\in W_A$. The game proceeds as follows: 
\begin{itemize}
    \item $A$ observes $x_0 \in X$ and $W_A \subseteq X$,  and sends a message\footnote{The tuple  $(x_0,W_A)$ can be seen as the type of sender in cheap talk games.}  $\sigma^A(x_0,W_A)= t \in \mathcal{M}$, where $\mathcal{M}$ is the set of all possible messages and $\sigma^A: X\times \mathcal{P}(X)\to \mathcal{M}$ is the strategy of $A$. We let $\mathsf{Strat}_A$ denote the set of all  functions $\sigma: X\times \mathcal{P}(X)\to \mathcal{M}$.
    \item $B$ receives $t$ and chooses a  probability distribution $\tau^B(t)= P_o$ on states,\footnote{In this case, this  is equivalent to $B$ having to choose one state and playing a mixed strategy described by $P_o$} where  $\tau^B: \mathcal{M}\to \mathsf{PD}(X)$ is the strategy of $B$, and $\mathsf{PD}(X)$ is the set of probability distributions $P: \mathcal{P}(X)\to [0, 1]$. We let $\mathsf{Strat}_B$ denote the set of all functions $\tau: \mathcal{M}\to \mathsf{PD}(X)$.
    \item  Let $\mathsf{DS}(X)$ be the set of all Dempster-Shafer mass functions $m: \mathcal{P}(X)\to [0, 1]$.  Let  \[g^*:\mathcal{M} \to \mathsf{DS}(X)\]
a map which assigns a mass function $g^*_t = g^*(t)$ to any message $t \in \mathcal{M}$. This function encodes $B$’s  belief about  the true state  after receiving message $t$. We assume that  $g^*_t(\varnothing)=0$ for any $t$. Thus, $\varnothing$ represents the contradictory event. 

\end{itemize}

The payoff (or utility) function of $A$ is \[U_A: X\times \mathcal{P}(X)\times \mathsf{Strat}_A\times\mathsf{Strat}_B\to [0, 1] \]   
\[
U_A(x, W, \sigma, \tau) = (\tau\sigma(x, W))(W).\]
That is, $A$’s payoff is the probability that $B$’s chosen state lies in $W_A$. 
The payoff function of $B$ is \[U_B: X\times \mathcal{P}(X)\times \mathsf{Strat}_A\times\mathsf{Strat}_B\to [- \infty, 0] \]   
\[
U_B(x, W, \sigma, \tau) = \log ((\tau\sigma(x, W))(\{x\})).\] That is, $B$’s payoff is the log of the probability that $B$ guesses the true state.
Notice that, if $U_B$ was defined without $\log$, then $B$'s best strategy would be to choose any distribution over the mode of the distribution which $B$ truly believes.
The use of log ensures that   $B$'s best strategy is to declare the probability distribution that $B$ truly believes.

\subsection{Analysis of the game}\label{ssec:game analysis}

In this section, we analyze the strategies adopted by the two players in the game described above. For a given message $t$, player $B$ chooses the probability distribution $P_o$
that maximizes their payoff given their belief $g^\ast_t$ and the specialization matrix $S^*$\footnote{The specialization matrix $S^*$ is assumed to be such that $m.S^*$ is a probability distribution which is equivalent to the condition that $^*(A,B) \neq 0$ iff  $|B|=1$/} $B$ uses to make decisions under the uncertainty presented by $g^\ast_t$ by transforming the mass function $g^\ast_t$ into a probability distribution $g^\ast_t\cdot S^*$ which is compatible with $g^\ast_t$. That is, $B$ uses the distribution $ g^*_t\cdot S^*$ to calculate $B$'s expected utility. Then, $B$'s best strategy is to choose the distribution $P_o$ that maximizes
\[
\sum_{x \in X} (g_0(t) \cdot S^*)(\{x\}) \log \big(P_o(\{x\})\big).
\]
By the log-sum inequality \cite[Theorem 2.7.1]{cover2006elements}, $B$'s best response is to choose the distribution
\[
\tau^B(t) = g^\ast_t \cdot S^*.
\]

As discussed in the introduction, we assume that $S^*$ is not known to the sender $A$; so in what follows we examine $A$'s strategy under three approaches---\emph{pignistic}, \emph{robust}, and \emph{optimistic}---which reflect different attitudes toward this uncertainty. The robust and optimistic approaches are the worst case and best case   scenarios for $A$ given the setup of the present game, respectively,  whereas the pignistic approach represents a middle ground. By Remark \ref{rem:specialization combination pignistic} and Lemma \ref{lemma: mu is in between}, these three approaches can be represented by  some specialization matrix. Similarly, any specialization matrix represents a particular attitude towards uncertainty. 

\begin{enumerate}
    \item \textbf{Pignistic approach.}  
    Following this approach, the sender assumes that the receiver chooses the probability distribution $\mathrm{bet}_P(g^\ast_t)$ obtained by uniformly redistributing any mass attached by $g^\ast_t$ among its elements. Thus, the sender's best strategy is to choose the message $t_0 \in \mathcal{M}$ such that
    \[
        t_0 \in \arg\max_{t \in \mathcal{M}} \mathrm{bet}_P(g^\ast_t)(W_A).
    \]
    Note that, in contrast to the robust approach discussed below, since $B$ may use any specialization matrix $S^*$, the pignistic approach does not necessarily guarantee a (nonzero) payoff  of $\max_{t \in \mathcal{M}} \mathrm{bet}_P(g^\ast_t)(W_A)$ to $A$.

    \item \textbf{Robust approach.}  
    Following this approach, the sender adopts a \emph{cautious} or \emph{pessimistic} attitude, choosing a message that maximizes their payoff under the assumption that the receiver chooses the \emph{worst} possible distribution (for the sender) consistent with the given message. 
    
    For any mass function $m$, let $\text{Prob}(m)$ denote the set of probability distributions consistent with $m$, i.e.,
    \[
        \text{Prob}(m) = \{ m \cdot S \mid S\in \textsf{Matr}(X) \; \text{such that}\; S(Q_1, Q_2) \neq 0 \implies |Q_2| = 1 \}.
    \]

    By Lemma \ref{lemma: mu is in between}, the best strategy for the sender in the robust approach is to choose $t_0 \in  \mathcal{M}$ such that
    \[
        t_0 \in \arg\max_{t \in  \mathcal{M}}\bel_{g^\ast_t}(W_A).
    \]
    The robust approach ensures the payoff $\max_{t \in \mathcal{M}}\bel_{g^\ast_t}(W_A)$ to the sender, regardless of $S^*$. 

    \item \textbf{Optimistic approach.}  
    Following this approach, the sender $A$ adopts an \emph{optimistic} attitude, choosing a message that maximizes $A$'s payoff assuming that the receiver $B$ chooses the \emph{best} possible distribution for $A$, consistent with the given message. By Lemma \ref{lemma: mu is in between}, the best strategy for the sender in the optimistic approach is to choose $t_0 \in \mathcal{M}$ such that
    \[
        t_0 \in \arg\max_{t \in  \mathcal{M}}\pl_{g^\ast_t}(W_A).
    \]
    Note that, since the receiver may choose any probability distribution consistent with $g^\ast_t$, the optimistic approach does not necessarily guarantee a non-zero payoff to~A. However, $\max_{t \in  \mathcal{M}}\pl_{g^\ast_t}(W_A)$ is the maximum payoff the sender can receive under any message and any specialization matrix $S^*$ used by the receiver.
\end{enumerate}

These three approaches form a spectrum of decision attitudes under uncertainty.

Including all three allows for the analysis to explore how sender--receiver dynamics vary with the sender’s attitude toward uncertainty---from cautious to neutral to optimistic---within the same underlying evidence structure.

\begin{remark}
    In the special case of $g^\ast_t$ being a probability distribution,  $\mathrm{bet}_P(g^\ast_t) = g^\ast_t$. Thus, from the sender's perspective, the game with the pignistic approach for the Dempster-Shafer mass function $g^\ast_t$ associated with the message $t$ is isomorphic to a similar game in which $g^\ast_t$ is replaced by the probability distribution $\mathrm{bet}_P(g^\ast_t)$.
\end{remark}

The following example illustrates how the sender's best strategy can differ across the three approaches to uncertainty (pignistic, robust, and optimistic) for the same function $g^\ast$.

\begin{example}\label{ex:attitude-dependence}
Consider an instance of the game in Section~\ref{ssec:game theoretic setup} with
\[
X = \{x_1, x_2, x_3, x_4\}, \qquad
W_A = \{x_1, x_2\}, \qquad
\mathcal{M} = \{t_1, t_2, t_3\},
\]
and posterior mass functions $g^*_t$ given by
\[
\begin{aligned}
g^*_{t_1}(\{x_1, x_2, x_3\}) &= 0.60, & g^*_{t_1}(\{x_3, x_4\}) &= 0.40, \\
g^*_{t_2}(\{x_1, x_2\}) &= 0.30, & g^*_{t_2}(\{x_3, x_4\}) &= 0.70, \\
g^*_{t_3}(\{x_2, x_3, x_4\}) &= 0.75, & g^*_{t_3}(\{x_3, x_4\}) &= 0.25.
\end{aligned}
\]
Evaluating $\mathrm{bet}_P$, $\bel$, and $\pl$ at $W_A = \{x_1, x_2\}$ yields:
\begin{center}
\begin{tabular}{c|ccc}
Message $t$ & $\mathrm{bet}_P(g^*_t)(W_A)$ & $\bel_{g^*_t}(W_A)$ & $\pl_{g^*_t}(W_A)$ \\
\hline
$t_1$ & $\mathbf{0.40}$ & $0$             & $0.60$ \\
$t_2$ & $0.30$          & $\mathbf{0.30}$ & $0.30$ \\
$t_3$ & $0.25$          & $0$             & $\mathbf{0.75}$
\end{tabular}
\end{center}
Hence,
\[
\begin{aligned}
\{t_1\} &= \arg\max_{t \in \mathcal{M}} \mathrm{bet}_P(g^*_t)(W_A), \\
\{t_2\} &= \arg\max_{t \in \mathcal{M}} \bel_{g^*_t}(W_A), \\
\{t_3\} &= \arg\max_{t \in \mathcal{M}} \pl_{g^*_t}(W_A).
\end{aligned}
\]
The sender's unique optimal message is therefore $t_1$ under the pignistic approach, $t_2$ under the robust approach, and $t_3$ under the optimistic approach.
\end{example}

\subsection{Cheap-talk equilibria with Dempster-Shafer prior}\label{ssec:equilibria DS prior}

We now discuss the equilibrium behavior in the cheap-talk game of Section \ref{ssec:game theoretic setup} when the common prior is represented by a Dempster-Shafer mass function.

Let $
g \in \mathsf{DS}\big(X \times \mathcal{P}(X)\big)$
be a Dempster-Shafer mass function representing the (common knowledge) prior joint belief regarding the true state and the sender’s winning set. Let $\sigma^A$ denote the sender’s strategy. For any possible message $t \in \mathcal{M}$, define
\[
\sw{t,\sigma^A} := {(\sigma^{A})}^{-1}(t) = \{(x, W) \in X \times \mathcal{P}(X) \;|\; \sigma^A(x, W) = t \}.
\]

If $\sigma^A$ is known to $B$, then  upon receiving message $t$, player $B$ (the receiver) conditions the prior belief function $g$ on $t$. Hence, $B$’s updated belief is given by the following  mass function: 
\[
g^\ast_t =\begin{cases}
    \big(g \oplus \mathbf{1}_{\sw{t,\sigma^A}}\big)\big|_{\mathcal{P}(X)} &  
\text{if } \pl_g(\sw{t,\sigma^A)}> 0,\\

g\big|_{\mathcal{P}(X)} & 
\text{ otherwise}\\
\end{cases} 
\]
where, if $m$ is any  mass function, $m\big|_{\mathcal{P}(X)}$ denotes its marginalization to $\mathcal{P}(X)$.  

\begin{remark}\label{rem:full conflict}
The case $\pl_g(SW(t,\sigma^A))=0$, or equivalently 
$conflict(g, \mathbf{1}_{\sw{t,\sigma^A}})=1$, corresponds to the scenario 
in which $A$'s message is inconsistent with $B$'s prior belief. In such a 
case, the prior cannot be combined with the new evidence contained in the 
message. Player $B$ may deal with such inconsistency in several ways. In this paper, we restrict attention to the case in which $B$ disregards 
the message whenever it is inconsistent with $B$'s prior. Other logical 
choices for $B$ include:
\begin{enumerate}
    \item[(i)] Disregarding the prior $g$ and forming a new prior 
    $\mathbf{1}_{\sw{t,\sigma^A}}$ relying solely on the message.
    
    \item[(ii)] Disregarding both pieces of evidence and choosing total 
    ignorance (i.e., $\mathbf{1}_{X \times \mathcal{P}(X)}$) as the prior.
    
    \item[(iii)] Using alternative rules for combining evidence (see 
    \cite{osti_800792}) that allow contradictory mass functions 
    to be combined.
\end{enumerate}
We leave it as future work to analyze effects of these different choices on the strategies of the players and outcome of the games. 
\end{remark}

The best-response strategies of both players for different types of receiver  are obtained by instantiating $g^\ast_t$ in the discussion in  Section~\ref{ssec:game analysis} with the updated belief   defined above. An equilibrium for the cheap-talk game with a Dempster-Shafer prior is   a tuple $(g, \sigma^A, \tau^B)$, where each coordinate is defined above.

\begin{enumerate}
    \item The function $g$ is a mass function describing $B$’s joint prior on the true state and $A$’s winning set. It is common knowledge (i.e., $A$ knows $g$, $B$ knows it, and both know that the other knows it, and so on.). For any message $t \in \mathcal{M}$,
    \[
      g^\ast_t = 
   \begin{cases}
     \big(g \oplus \mathbf{1}_{\sw{t,\sigma^A}}\big)\big|_{\mathcal{P}(X)} &  
    \text{if } \pl_g(\sw{t,\sigma^A}) > 0, 
    \\
    g\big|_{\mathcal{P}(X)}&
    \text{ otherwise}\\
   \end{cases} 
    \]

    \item $\tau^B(t)=g^\ast_t  \cdot S^*$,  where $S^*\in \mathsf{Matr}(X)$ is the specialization matrix used to resolve uncertainty in $g^\ast_t$.

    \item If the sender adopts the \emph{pignistic approach}, then

    \begin{equation} \label{eq:best pignistic}
        \sigma^{A,P}(x, W) \in 
    \arg\max_{t \in \mathcal{M}} 
    \mathrm{bet}_P( g^\ast_t)(W_A).
    \end{equation}

    \item If the sender adopts the \emph{robust approach}, then 
    \begin{equation} \label{eq:best robust}
         \sigma^{A,R}(x, W) \in 
    \arg\max_{t \in \mathcal{M}} 
   \bel_{ g^\ast_t}(W_A).
    \end{equation}

    \item If the sender adopts the \emph{optimistic approach}, then 
    \begin{equation} \label{eq:best optimistic}
         \sigma^{A,O}(x, W) \in 
    \arg\max_{t \in \mathcal{M}} 
   \pl_{ g^\ast_t}(W_A).
    \end{equation}

\end{enumerate}
For $Y \in \{P,R,O\}$, let $\Sigma_{best}^Y$ denote the set of strategies satisfying the corresponding condition in \eqref{eq:best pignistic}--\eqref{eq:best optimistic}.

\begin{remark}
When the prior $g$ is itself an additive probability distribution on $X \times \mathcal{P}(X)$, Dempster conditioning reduces to standard Bayesian conditioning and all three equilibrium conditions \eqref{eq:best pignistic}-\eqref{eq:best optimistic} coincide with classical cheap-talk equilibrium. For a general non-additive mass function $g$,  Dempster conditioning followed by the pignistic transform need not coincide with Bayesian conditioning of the pignistic prior $\mathrm{bet}_P(g)$: thus, even under the pignistic approach, preserving Dempster-Shafer prior evidence prior leads to different results.
\end{remark}

\begin{example}[Babbling equilibrium]\label{ex:babbling}
Let $\sigma^A$ be a strategy such that 
\[
\sigma^A(x, W) = t_0 
\quad \text{for all } 
x \in X, \; W \subseteq X,
\]
for some fixed message $t_0$. Such a strategy is completely uninformative to $B$, that is, 
\[
\mathbf{1}_{\sw{t_0}} = \mathbf{1}_{X \times \mathcal{P}(X)}.
\]
Since $A$’s message carries no information, $B$’s posterior does not change, and any message $t_0$ leaves $B$’s behavior unchanged. In this case, $B$’s strategy is simply to choose the distribution $P_o =  g^\ast_t\cdot S^\ast$, based directly on the prior mass function $g$ and the specialization matrix $S^\ast$ they use to resolve uncertainty. Consequently, any strategy, including $\sigma^A$, is among $A$’s best responses for any approach, since their message has no effect on $B$’s action. 

This situation therefore constitutes an equilibrium of the game, analogous to the \emph{babbling equilibrium} in classical cheap-talk models \cite[Chapter~6]{FudenbergTirole1991}, where communication fails to convey any information and players act solely based on their prior beliefs.
\end{example}

\begin{example}[Persuasion with a commonly known goal]\label{ex:tiglath-pileser}
Let $X = 2^{\Prop}$, where $\Prop$ is a finite set of propositions. We identify each state $x \in X$ with a valuation on $\Prop$: a proposition $\alpha \in \Prop$ is true in state $x$ if $\alpha \in x$, and false otherwise.

Let $\Prop_1 \subseteq \Prop$ be the subset of propositions whose truth values in the true state $x_0$ are commonly known by both players, and let $X_1 \subseteq X$ be the set of states consistent with this common knowledge:
\[
x \in X_1 \iff \forall \alpha \in \Prop_1\; (\alpha \in x \Leftrightarrow \alpha \in x_0).
\]
Suppose $A$'s objective is to convince $B$ that all propositions in a given set $\Prop_2 \subseteq \Prop$ are true, so that
\[
W_A = \{ x \in X \mid \Prop_2 \subseteq x \},
\]
and suppose $W_A$ is also common knowledge, captured by the prior $g = \mathbf{1}_{X_1 \times \{W_A\}}$. Let $\mathcal{M} := X$, and consider the sender strategy
\[
\sigma^A(x, W) = x \cup \Prop_2, \qquad \forall (x, W) \in X \times \mathcal{P}(X).
\]
For any message $t \in X$,
\[
\sw{t,\sigma^A} = \{x' \in X \mid x' \cup \Prop_2 = t \} \times \mathcal{P}(X),
\]
and $B$'s updated mass function is
\[
g^*_t =
\begin{cases}
\mathbf{1}_{X_1 \cap \pi_1(\sw{t,\sigma^A})} & \text{if } X_1 \cap \pi_1(\sw{t,\sigma^A}) \neq \emptyset, \\
\mathbf{1}_{X_1} & \text{otherwise.}
\end{cases}
\]

Let $\tau^B(t) := g^*_t \cdot S^*$ for some $S^* \in \mathsf{Matr}_1(X)$. We verify that $(g, \sigma^A, \tau^B)$ is an equilibrium (for $W = W_A$) under all three approaches by checking that $A$ cannot improve upon $t = \sigma^A(x, W_A)$ for any $x \in X_1$:
\begin{enumerate}
    \item[(1)] If $X_1 \cap W_A = \emptyset$ (i.e., $\Prop_2$ is inconsistent with the known truth values on $\Prop_1$), then every focal set of $g^*_t$ is contained in $X_1$ and hence disjoint from $W_A$. Thus $A$'s payoff is $0$ for every message $t \in \mathcal{M}$, and $\sigma^A$ is trivially optimal.
    \item[(2)] Suppose $X_1 \cap W_A \neq \emptyset$. Let $\Prop_1^+ := \Prop_1 \cap x_0$ and $\Prop_1^- := \Prop_1 \setminus x_0$ denote the propositions in $\Prop_1$ known to be true and false, respectively; then $\Prop_2 \cap \Prop_1^- = \emptyset$. Consider any message $t \in \mathcal{M}$:
    \begin{enumerate}
        \item[(a)] If $X_1 \cap \pi_1(\sw{t,\sigma^A}) \neq \emptyset$ (which holds if and only if $\Prop_2 \subseteq t$ and $t$ agrees with $x_0$ on $\Prop_1 \setminus \Prop_2$; in particular, this holds for $t = \sigma^A(x, W_A) = x \cup \Prop_2$ whenever $x \in X_1$), then
        \[
        X_1 \cap \pi_1(\sw{t,\sigma^A}) = \big\{x' \in X_1 \;\big|\; \forall \alpha \in \Prop \setminus \Prop_2\; (\alpha \in x' \Leftrightarrow \alpha \in t) \big\}.
        \]
        Hence $|X_1 \cap \pi_1(\sw{t,\sigma^A})| = 2^{|\Prop_2 \setminus \Prop_1^+|}$ and $|X_1 \cap \pi_1(\sw{t,\sigma^A}) \cap W_A| = 1$. Consequently, $\mathrm{bet}_P(g^*_t)(W_A) = 2^{-|\Prop_2 \setminus \Prop_1^+|}$, $\bel_{g^*_t}(W_A)$ equals $1$ if $\Prop_2 \subseteq \Prop_1^+$ and $0$ otherwise, and $\pl_{g^*_t}(W_A) = 1$, all independent of $t$.
        \item[(b)] If $X_1 \cap \pi_1(\sw{t,\sigma^A}) = \emptyset$ (either because $\Prop_2 \not\subseteq t$ or because $t$ disagrees with $x_0$ on $\Prop_1 \setminus \Prop_2$), then $g^*_t$ reverts to $\mathbf{1}_{X_1}$. Since $|X_1| = 2^{|\Prop \setminus \Prop_1|}$ and $|X_1 \cap W_A| = 2^{|\Prop \setminus (\Prop_1 \cup \Prop_2)|}$, we obtain $\mathrm{bet}_P(\mathbf{1}_{X_1})(W_A) = 2^{-|\Prop_2 \setminus \Prop_1^+|}$, $\bel_{\mathbf{1}_{X_1}}(W_A)$ equals $1$ if $\Prop_2 \subseteq \Prop_1^+$ and $0$ otherwise, and $\pl_{\mathbf{1}_{X_1}}(W_A) = 1$---identical to subcase (a).
    \end{enumerate}
    Thus no deviation $t \in \mathcal{M}$ improves $A$'s criterion under any of the three approaches.
\end{enumerate}
\end{example}

\begin{example}[Persuasion with a penalty for detectable lying]\label{ex:Tiglath Pileser with penalty when caught lying}
Consider a variation of Example~\ref{ex:tiglath-pileser} in which sending a message $t \notin X_1$ (a statement contradicting the commonly known truth values on $\Prop_1$) imposes a payoff penalty, yielding payoff $-1$ to $A$ regardless of $B$'s response. To avoid being caught lying, $A$ only sends messages consistent with $\Prop_1$. For any non-empty winning set $W \subseteq X$, let $\Prop_W := \bigcap_{x' \in W} x'$ denote the set of propositions true in every state of $W$ (so $\Prop_{W_A} = \Prop_2$), and set $\Prop_\emptyset := \emptyset$. Unlike $\sigma^A$ in Example~\ref{ex:tiglath-pileser} (which violates $\Prop_1$ whenever $\Prop_2 \cap \Prop_1^- \neq \emptyset$), the strategy $\sigma^{TP}(\Prop_1)$ defined by
\[
\sigma^{TP}(\Prop_1)(x, W) := x \cup (\Prop_W \cap \Prop_1^c)
\]
never contradicts $\Prop_1$ for $x \in X_1$ and depends explicitly on $\Prop_1$. An argument analogous to Example~\ref{ex:tiglath-pileser} shows that $(g, \sigma^{TP}(\Prop_1), \tau^B)$ is an equilibrium under all three approaches.
\end{example}

\subsection{Prior on the sender's strategies}\label{ssec:priors on strartegies}
In this section, we discuss a variant of the game described in Section \ref{ssec:game theoretic setup}, which also considers the situation in which $B$ has a prior on the strategy   $A$
would use. 

Let $\mathsf{Strat}_A$ denote the set of all possible strategies of the sender $A$. Let
$G \in \mathsf{DS}\big(\mathsf{Strat}_A\big)$ be the mass function describing the  prior that the receiver $B$ has on $A$'s strategy, which is known to $A$. For any message $t \in \mathcal{M}$ and any set of strategies $\Sigma \subseteq \mathsf{Strat}_A$,  let 
\[
\sw{t, \Sigma }
= \bigcup_{\sigma \in \Sigma} \sw{t, \sigma}.
\]

For any message $t$, the mass function $G:\mathcal{P}(\mathsf{Strat}_A) \to [0,1]$ induces a mass function $G^*_t: \mathcal{P}(X \times \mathcal{P}(X))\to [0,1]$ by transferring the mass attached to the set $\Sigma$ in $G$ to the set $\sw{t, \Sigma }$. Intuitively, knowing that $A$’s strategy is in $\Sigma$ and that the received message is $t$, the true state and $A$’s winning set must be in $\Sigma^{-1}(t)$. Formally, for any $\mathcal{Z} \subseteq X \times \mathcal{P}(X)$,
\[
G^*_t(\mathcal{Z}) = \sum \{G(\Sigma) \mid \Sigma \subseteq \mathsf{Strat}_A \, \& \, \,  \sw{t,\Sigma} = \mathcal{Z}   \}
\]

In this case, the receiver’s updated belief $g^\ast_t$ is obtained by combining the prior $g$ with $G^\ast_t$ and then marginalizing to $\mathcal{P}(X)$: 
\[
g^*_t = 
\begin{cases}
(g \oplus G^*_t)\big|_{\mathcal{P}(X)}, & \text{if } \text{conflict}(g, G^*_t) < 1, \\
g\big|_{\mathcal{P}(X)}, & \text{otherwise,}\footnote{The otherwise case here corresponds to scenario in which message $t$ of $A$ is inconsistent with $B$'s prior. As discussed in Remark \ref{rem:full conflict}, while several approaches can be adapted to deal with this inconsistency, in this paper we only focus on the particular choice in which $B$ disregards contradicting evidence and retains the original prior.}
\end{cases}
\]
\footnote{If the new evidence completely conflicts with the prior, the receiver ignores both, reverting to the vacuous belief.}  
where $\oplus$ denotes Dempster’s rule of combination.

The best strategies of the two players are then determined by this $g^*_t$, the receiver's specialization matrix $S^*$, and the sender's attitude to  uncertainty, as discussed in Section~\ref{ssec:game analysis}.


\begin{remark}
If we assume that $g$ and $G$ are common knowledge and that both players are fully rational, then it is common knowledge that $A$ will only play strategies that are best responses (for a given receiver type) for the given $g$ and $G$, according to their attitude toward uncertainty. 

If the receiver knows the sender's attitude  $Y \in \{P, R, O\}$ to uncertainty, then 
\[
\bel_{G}(\Sigma^Y_{\text{best}}) = 1.
\]

However, in many real-life scenarios, players are not fully rational, and this condition may not hold.
\end{remark}

\begin{remark}
Note that the cheap talk equilibrium discussed in the previous section, where $A$'s strategy is common knowledge, can be seen as a special case of the game described in this section with  $G$ assigning mass $1$ to the singleton containing  only one  (equilibrium) strategy. 
\end{remark}

\begin{example}[Honest sender]
Let $\mathcal{M} = \mathcal{P}(X)\setminus \{\emptyset\}$, and suppose that  it is common knowledge that $A$ is honest but not necessarily fully transparent, and this is the only information available to $B$.  Then, $g=\mathbf{1}_{X \times \mathcal{P}(X)}$ and 
  $G = \mathbf{1}_{\mathsf{Strat}^h_A }$,
where 
\[
\mathsf{Strat}^h_A : = \{\sigma \in \mathsf{Strat}_A \mid \forall x \forall W( x \in \sigma(x,W))\}.
\]

In this case, $g^\ast_t = \mathbf{1}_t$ for every $t \in \mathcal{M}$. Hence, $B$’s best strategy is to choose the distribution $\mathbf{1}_t\cdot S^\ast$, where $S^\ast$ is their specialization matrix.

We now consider $A$’s best strategy under the three attitudes discussed above. 
\begin{enumerate}
    \item \textbf{Pignistic approach.}  
    In this case, $A$’s best strategy  is  $ \sigma^A$ such that
    {\small
    \[
    \sigma^A(x,W) \in  \arg\max_{x \in t \in  \mathcal{M}} \mathrm{bet}_P(\mathbf{1}_t)(W)
    = \arg\max_{x \in t \in \mathcal{M}} \mathrm{Unif}_t(W)
    = \arg\max_{x \in t \in \mathcal{M}} \frac{|t \cap W|}{|t|},
    \]
    }
    where $\mathrm{Unif}_t$ denotes the uniform probability distribution on $t$.  That is, if $x \in W$, $A$’s best strategy is to send some $t$ such that $x \in t \subseteq W$, ensuring a payoff of $1$;  
    if $x \notin W$, $A$'s best strategy is to send $t = \{x\} \cup W$, ensuring a payoff of $\frac{|W|}{1 + |W|}$.\footnote{It is straightforward to verify that this strategy remains one of the best responses even when the players share a (common) prior $g$ on $\mathcal{P}(X) \times \mathcal{P}(\mathcal{P}(X))$. The payoff remains similar if $g$ assigns non-zero plausibility to $W$, and is $0$ otherwise.}

    \item \textbf{Robust approach.}  
 In this case, $A$’s best strategy  is  $ \sigma^A$ such that
    \[
     \sigma^A(x,W) \in \arg\max_{x  \in t \in \mathcal{M}}\bel_{\mathbf{1}_t}(W).
    \]
    If $x \in W$, $A$’s best strategy is   to send some $t$ such that $x \in t \subseteq W$ ensuring a payoff of $1$;  
    if $x \notin W$, $A$ cannot ensure a non-zero payoff while being honest.

   \item \textbf{Optimistic approach.}  
  In this case, $A$’s best strategy  is  $ \sigma^A$ such that
   \[
   \sigma^A(x,W) \in  \arg\max_{x  \in t \in \mathcal{M}}\pl_{\mathbf{1}_t}(W).
   \]
   That is, $A$’s best strategy is to send  any $t$ such that $x \in t$ and  $t \cap W \neq \emptyset$.  
   For any such $t$, $A$ has the possibility of obtaining a payoff of $1$ for receivers using certain specialization matrices $S^\ast$ that are most favorable to the sender.
\end{enumerate}
\end{example}

\begin{remark}
Note that the strategy of choosing $t = \{x\}$ if $x \in W$, and $t = \{x\} \cup W$ otherwise, is one of the best strategies for an honest sender across all approaches.
\end{remark}
\begin{example}[Honest sender with partial information on true state]
Consider a  variation of the previous example in which 
$B$ has some partial knowledge about the true state of the world. This is represented by an equivalence relation 
$R \subseteq X \times X$ encoding the $B$’s uncertainty, which we assume to be  common knowledge. For any state $x$,  we let  $[x]$ denote  the equivalence class of $x$ defined by $R$, representing set of states that $B$ believes could be the true state when the actual state is $x$.

As in the previous example, we assume that $A$ is honest, and this is common knowledge. Moreover, $B$ has no other information. In this case,
\[
g = \mathbf{1}_{[x] \times \mathcal{P}(X)}
\quad \text{and} \quad
G^\ast_t = \mathbf{1}_{t \times \mathcal{P}(X)},
\]
 Thus,
\[
g^*_t = \mathbf{1}_{t \cap [x]}.
\]

Hence, $B$’s best strategy is to choose the distribution
\[
g^*_t\cdot S^\ast = \mathbf{1}_{t \cap [x]}\cdot S^*,
\]
where $S^*$ is the receiver’s specialization matrix.

Under the \textbf{pignistic} and \textbf{optimistic} approaches by the sender, the analysis of the  best strategies and payoffs remains the same as in the previous example, except that $W$ is replaced by $W \cap [x]$.

For the \textbf{robust approach}, the sender can ensure a payoff of $1$ if $x \in W$ by sending any message $t$ s.t.~$x \in t \subseteq [x] \cap W$.   If $x \notin W$ , then for any  $t$ s.t. $x \in t$,  $t \not \subseteq W$. Hence, $A$'s  payoff will be zero.  Therefore, an honest sender cannot ensure a  non-zero payoff when $x \not \in W$.
\end{example}

\begin{example}[Ashwatthama is Dead]
\label{ex:ashwatthama}
In the Indian epic \emph{Mahabharata}, the Pandavas aim to defeat Guru Drona by convincing him that his son, Ashwatthama, is dead, thereby causing him to lose his will to fight. Drona trusts only Yudhishthira, who is known never to lie. To enable a truthful yet persuasive message, under the guidance of Lord Krishna, the Pandavas kill an elephant named Ashwatthama, allowing Yudhishthira to truthfully declare, “Ashwatthama is dead.” Drona, biased by context, interprets this message as referring to his son rather than the elephant, drops his weapon, and is subsequently killed.

Consider a simplified formalization of this scenario within the framework of Section \ref{ssec:game theoretic setup} in which   
 Yudhishthira is  the sender ($A$), and Drona  the receiver ($B$).  
The state space is $X = \mathcal{P}(\mathsf{Prop})$, with $\mathsf{Prop} := \{p_1, p_2\}$, and 
\[
p_1: \text{``Drona's son is dead”}, 
\quad
p_2: \text{“Some other Ashwatthama  is dead.”}
\]
The message space is $\mathcal{M}=\mathcal{P}(X)\setminus \{\emptyset\}$. 
The space $X$ can be represented as follows, where the true state $x_0$ is the state $01$,  $W_A = \val{p_1} = \{x\in X \mid p_1\in x\}$ is shaded in blue and $t = \val{p_1\vee p_2}$ in red:
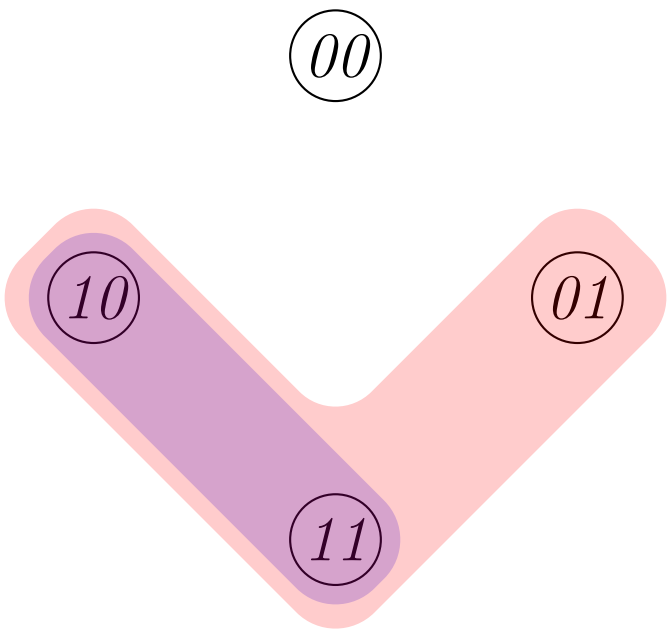
\begin{center}
\begin{tikzpicture}[scale=0.8, every node/.style={draw, circle, inner sep=1pt}]

\node (11) at (0, 0) {11};
\node (100) at (-2, 2) {10};
\node (00) at (0, 4) {00};
\node (001) at (2, 2) {01};

\filldraw[thick, blue, opacity=0.2, rounded corners=10pt] 
     (0,-0.7) -- (-2.7, 2) -- (-2,2.7) -- (0.7,0) -- cycle;

\filldraw[thick, red, opacity=0.2, rounded corners=10pt] 
     (0,-0.9) -- (-2.9, 2) -- (-2,2.9) -- (0,0.9) -- (2,2.9) -- (2.9,2) -- cycle;

\end{tikzpicture}
\end{center}

 The sender A’s possible  strategies are restricted to the set of honest strategies:
\[
\mathsf{Strat}^h_A = \{\sigma \in \mathsf{Strat}_A \mid \forall x\forall W(x \in \sigma(x, W))\},
\]
ensuring that A always reports a set containing the true state. Consider the set of strategies $\Sigma$ defined as follows:

\[
\Sigma =\{\sigma \in  \mathsf{Strat}_A  \mid  p_1 \not \in x \implies \sigma(x, W)= X \}. 
\]

Assume $g = \mathbf{1}_{X \times \mathcal{P}(X)}$, i.e., $B$ has no prior over the true state and  $A$'s winning set.  
However, $B$’s prior $G$ on $A$’s strategy reflects his  bias:
\[
G(\Sigma \cap \mathsf{Strat}^h_A) = 0.8, 
\qquad
G(\mathsf{Strat}^h_A) = 0.2.
\]

This prior captures Drona's bias that he will receive the message about ``Ashwatthama's death'' if this news is relevant to him, i.e.~if the Ashwatthama in question is his own son rather than any other individual. In other words, Drona's contextual bias and trust in Yudhishthira are exploited by the Pandavas. For the message $t = \val{p_1 \vee p_2} = \{x_0\} \cup W_A$,
\[
\sw{t, \Sigma \cap \mathsf{Strat}^h_A} = \val{p_1} \times \mathcal{P}(X),
\qquad
\sw{t, \mathsf{Strat}^h_A} = \val{p_1 \vee p_2} \times \mathcal{P}(X).
\]
Hence, we obtain
{\small
\[
g^*_t(\val{p_1}) = G^*_t\big(\val{p_1} \times \mathcal{P}(X)\big) = g^*_t(W_A) = 0.8,
\qquad
g^*_t(\val{p_1 \vee p_2}) = G^*_t\big(\val{p_1 \vee p_2} \times \mathcal{P}(X)\big) = 0.2.
\]
}

Hence, message $t$ guarantees Yudhishthira a payoff of at least $0.8$, regardless of the specialization matrix $S^*$ used by Drona.

If, on the other hand, $G = \mathbf{1}_{\mathsf{Strat}^h_A}$, i.e., $B$ has no bias, then the sender cannot ensure non-zero payoff by sending message $t$.  
In fact, in this case, no message allows an honest sender to  achieve a guaranteed  payoff greater than $0$\footnote{This example naturally suggests an extension in which the sender can manipulate the state before communication (e.g., killing the elephant), thereby combining strategic signaling with state control \cite{spence1978job,bergemann2019information}.}.
\end{example}

\subsection{Discounting}\label{ssec:discounting}
In the present section, we discuss scenarios in which the receiver $B$ might not completely trust the message received, either due to the unreliability of the communication channel and/or $B$'s inability to correctly interpret the message. In such cases, $B$ may {\em discount}\footnote{In  Dempster-Shafer theory, discounting has been commonly used as a method to account for different credibilities of different sources of evidence \cite{smets1994transferable,shafer1976mathematical}.} the information $B$ infers  from the received message. For any message $t$, let $G^*_t$ be the mass function induced by $t$ on $\mathcal{P}(X \times \mathcal{P}(X))$. The receiver's  discount  by a factor $\alpha\in [0, 1]$ is formally represented by  the mass function  $G^\alpha_t$ defined as follows: 

\[G^\alpha_t(\mathcal{Z})=
\begin{cases}
    \alpha G^\ast_t(\mathcal{Z}) & \text{if } \mathcal{Z}\subsetneq X \times \mathcal{P}(X)\\
    \alpha G^*_t(X \times \mathcal{P}(X))+ 1- \alpha & \text{if } \mathcal{Z} = X \times \mathcal{P}(X).
\end{cases}
 \]

Consequently, 
\[
 g^*_t = 
 \begin{cases}
     (g \oplus G^\alpha_t)\big|_{\mathcal{P}(X)} & \mbox{if } \mathrm{conflict}(g,G^\alpha_t)<1, \\
     g\big|_{\mathcal{P}(X)} &  \mbox{otherwise}.
 \end{cases}
\]
The best strategies of the two players are then determined by the $g^*_t$  above and $A$'s approach to uncertainty  as discussed in Section \ref{ssec:game analysis}. 
The following example discusses $A$'s  best  strategy in situations in which $B$  applies discounting under the assumption that the message is transmitted correctly.

\begin{example}\label{ex:discounting}
Let $X = \{w, x, y, z\}$ and suppose $G(\{\sigma_0\}) = 1$, where for all $W \subseteq X$,
\[
\sigma_0(w,W) = \sigma_0(x,W) = s, \qquad \sigma_0(y,W) = t, \qquad \sigma_0(z,W) = u
\]
for distinct messages $s, t, u \in \mathcal{M}$. Suppose $B$'s prior $g$ is given by
\[
g\big(\{w,x,z\} \times \mathcal{P}(X)\big) = 0.9, \qquad g\big(\{y\} \times \mathcal{P}(X)\big) = 0.1,
\]
and let $A$'s winning set be $W_A = \{w, y\}$.

In the absence of discounting ($\alpha = 1$), the posterior mass functions are
\[
g^*_t(\{y\}) = 1, \qquad g^*_s(\{w,x\}) = 1, \qquad g^*_u(\{z\}) = 1,
\]
so sending message $t$ yields a payoff of $1$ and is uniquely optimal for $A$ under all three approaches (whereas $s$ yields $\mathrm{bet}_P(g^*_s)(W_A) = 0.5$, $\bel_{g^*_s}(W_A) = 0$, $\pl_{g^*_s}(W_A) = 1$).

Now suppose $B$ places low trust in the message, applying credibility weight $\alpha = 0.3$ (i.e., discounting the message by $1 - \alpha = 0.7$). Combining $g$ with $G^{0.3}_m$ for each $m \in \{t, s, u\}$ yields:
\begin{center}
\begin{tabular}{lll}
$g^*_t(\{y\}) = \tfrac{10}{73} \approx 0.137$, & $g^*_t(\{w, x, z\}) = \tfrac{63}{73} \approx 0.863$, & \\[4pt]
$g^*_s(\{w,x\}) = \tfrac{27}{97} \approx 0.278$, & $g^*_s(\{w, x, z\}) = \tfrac{63}{97} \approx 0.649$, & $g^*_s(\{y\}) = \tfrac{7}{97} \approx 0.072$, \\[4pt]
$g^*_u(\{z\}) = \tfrac{27}{97} \approx 0.278$, & $g^*_u(\{w, x, z\}) = \tfrac{63}{97} \approx 0.649$, & $g^*_u(\{y\}) = \tfrac{7}{97} \approx 0.072$.
\end{tabular}
\end{center}
Evaluating the pignistic probabilities assigned to $W_A = \{w, y\}$, we find
{\small
\[
\mathrm{bet}_P(g^*_s)(W_A) = \frac{83}{194} \approx 0.428 > \frac{31}{73} \approx 0.425 = \mathrm{bet}_P(g^*_t)(W_A) > \frac{28}{97} \approx 0.289 = \mathrm{bet}_P(g^*_u)(W_A).
\]
}
(In fact, $\mathrm{bet}_P(g^*_s)(W_A) > \mathrm{bet}_P(g^*_t)(W_A)$ holds for every $\alpha \in (0, 0.4)$.) Thus, under the pignistic approach with $\alpha = 0.3$, $A$'s optimal message switches from $t$ to $s$.

Intuitively, message $t$ points exclusively to state $y \in W_A$, which guarantees payoff $1$ under full trust ($\alpha = 1$), but suffers high conflict ($conflict(g, G^*_t) = 0.9$) with $B$'s prior $g$. When $B$ heavily discounts incoming messages, a high-conflict claim fails to dislodge $B$'s prior mass on $\{w, x, z\}$. By contrast, message $s$ narrows $\{w, x, z\}$ to $\{w, x\}$ with low conflict ($conflict(g, G^*_s) = 0.1$), shifting mass within $B$'s dominant prior focal set toward $w \in W_A$ and achieving a higher pignistic payoff. Analogous examples show that discounting can likewise alter $A$'s optimal message under the robust and optimistic approaches.
\end{example}

\section{Cheap talk games with asymmetric priors}\label{sec:Asymmetric priors}
In the previous section, we assumed that, for any message $t$,  the mass function $g^*_t$  is common knowledge. However, in many cases, $A$ might not know the exact mass function describing $B$'s  beliefs about the true state and $A$'s winning set. In this section, we discuss some  scenarios in which $A$ does not know $g^\ast_t$ but has some estimate of it. 
\footnote{When such an estimate is faithful, that is, when $g^*_t$ is consistent with the sender's information, this problem can be seen as the Dempster–Shafer counterpart of \emph{robust persuasion}, where senders design signals that perform well across uncertain receiver priors or responses \cite{bose2014mechanism,beauchene2019ambiguous,kellner2018endogenous}. Much of this literature relies on partial commitment, maxmin preferences, or multiple priors  to represent ambiguity in the sender’s knowledge of the receiver’s prior beliefs. 
}

\subsection{When the receiver has additional private information}

So far, we have considered ambiguity represented \emph{within} a given mass function, i.e., uncertainty about the true state of the world captured by $g^*_t$. In this section, we introduce a second level of uncertainty, concerning \emph{the mass function itself}. 

In particular, the sender might not know the exact mass function $g^*_t$ that describes the receiver’s joint beliefs about the true state and the sender’s winning set. Instead, for any message $t$, we assume that a coarser prior  $h^*_t$ is common knowledge among the players. This prior represents the information available before the receiver possibly acquires additional evidence (for example, through private tests or external verification). This evidence will be encoded by another  specialization matrix $T$ used to compute  the receiver’s final belief  $g^*_t$ from  $h^*_t$ as follows
\begin{equation}
\label{eq: prior ambiguity specif}
    g^*_t =  h^*_t \cdot T.
\end{equation}
 The sender does not know $T$, only that some such $T$ exists and is used to compute  $g^*_t$ via \eqref{eq: prior ambiguity specif}. 

We only discuss the case of the sender  $A$'s \emph{robust} attitude toward this higher-order ambiguity: $A$ chooses a message to maximize $A$'s minimal expected payoff across all possible specializations consistent with $ h^*_t$. This corresponds to a max–min optimization over all possible $ g^*_t$ which can arise from $h^*_t$. The analysis for a sender who has a pignistic or optimistic attitude towards this higher order uncertainty can be done in a similar manner.

\begin{example}[Engine salesman]\label{ex:car salesman}
Consider a scenario in which a  salesman (sender $A$) tries to sell an engine to a car company (receiver $B$). 
The company’s decision depends on three features of  the engine: speed ($s$), reliability ($r$), and lifespan ($l$), each evaluated on a five-point scale very good  (5), good  (4), average  (3), poor  (2), very poor  (1). 
Thus, the set of possible states of the engine is 
\[
X =  \{1, 2, 3, 4, 5\}^{\{s,r,l\}}.
\]
In what follows, we  represent elements of $X$ as the 
triples $(a,b,c)$, where $a,b,c \in  \{1, 2, 3, 4, 5\}$, of the values assigned to $s$, $r$, and $l$, respectively. In this scenario, the  salesman wins the contract if they convince the company that the engine is \emph{good} or \emph{very good} on all three parameters, i.e.
\[
W_A =\{5,4\}^{\{s,r,l\}},
\]
and this is common knowledge.

Initially, the salesman provides a technical report (message $t$) on the engine, from which the company forms preliminary beliefs about its performance on each feature. 
 Let $\mathcal{M}$ denote the set of all possible technical reports (messages). We assume that the company is transparent about its method for assessing technical reports. Hence, the map 
 $h^*: \mathcal{M} \to \mathsf{DS}(X)$
 is common knowledge.

After forming these initial beliefs, the company may perform additional private tests on the engine, which yield more specific evidence and refine $h^*_t$ to a new mass function $g^*_t = h^*_t \cdot T$, where $T$ is a specialization matrix representing the outcome of these tests. 
The salesman does not know which result $T$ will ensue, but they know that the company's final beliefs will be determined both by its assessment of the technical report and the tests. The salesman also knows that, since tests are expensive, the company will perform them only when the information provided by the sender is incomplete or ambiguous. Trusted, well-specified reports are typically not re-tested.

The salesman can choose between two possible reports, $t_1$ and $t_2$, which induce the following initial mass functions:
\[
h^*_{t_1}(\{(4,4,4)\}) 
= h^*_{t_1}(\{(3,4,4)\}) 
= h^*_{t_1}(\{(2,4,4)\}) = 1/3\]
\[
h^*_{t_2}(\{(4,4,4),(3,4,4)\}) = 1.
\]
Notice that $h^*_{t_1}$ is a probability distribution, indicating that $t_1$ is a complete and unambiguous report, upon receiving which, the company will not perform further tests, while $h^*_{t_2}$ is not, and hence the company may perform further tests.

If the salesman $A$ knew that $h^*_t = g^*_t$ (that is, no further testing would occur), then, under the pignistic or optimistic approaches to the uncertainty presented by $g^*_t$, $A$ would prefer to send $t_2$, since
\[
\mathrm{bet}_P(h^*_{t_2})(W_A) = \tfrac{1}{2} 
> \tfrac{1}{3} = \mathrm{bet}_P(h^*_{t_1})(W_A),
\]
and $\pl_{h^*_{t_2}}(W_A) = 1$.\footnote{Under the robust approach, the sender would prefer  $t_1$, as it is the only choice ensuring a non-zero payoff.}

However, given that the salesman knows that the company will perform further tests refining $h^*_t$ upon receiving incomplete or ambiguous reports, they must account for the fact that the ensuing $g^*_t$ could be any specialization of $h^*_t$. 
For example, after receiving report $t_2$, the company may run a test indicating that the engine is  more likely to have \emph{average} speed than \emph{good} speed, leading to
\[
g^*_{t_2}(\{(4,4,4)\}) = 0.2, \quad
g^*_{t_2}(\{(3,4,4)\}) = 0.8.
\]

This would reduce the salesman’s expected payoff ($0.2$) to below $1/3$ under both the pignistic and the  optimistic approaches. 
In contrast, by sending $t_1$, no additional refinement occurs; thus, the salesman can still expect a  payoff of $1/3$ under the pignistic and optimistic approach to  uncertainty represented by $g^*_t$.

Consequently, a salesman adopting a \emph{robust} approach toward this higher-order uncertainty (i.e., optimize their decision based on the worst-case results for the company's further tests)   and a pignistic or optimistic approach towards the uncertainty represented by $g^*_t$ will prefer $t_1$. 
By contrast, a salesman who expects that the company’s tests will likely be favorable (redistributing more mass toward their winning set) may still prefer $t_2$. 
Note that, under the robust approach to uncertainty represented by $g^*_t$, the sender’s best choice remains $t_1$ regardless.
\end{example}

In what follows, we formally analyze the best strategies for a sender who applies the robust approach to the higher order uncertainty (namely about  further specializations of $h^*_t$) and any of the three  approaches to the lower-order uncertainty represented by $g^*_t$. We start with an auxiliary lemma.


\begin{lemma}\label{lem:robust higher-level}
For any message $t$ and $W \subseteq X$,

\[ \min_{S \in \mathsf{Matr}(X)} \bel_{h^*_t\cdot S}(W) = \min_{S \in \mathsf{Matr}(X)}  \mathrm{bet}_P(h^*_t \cdot S)(W)= \min_{S \in \mathsf{Matr}(X)}  \pl_{h^*_t\cdot S}(W) = \bel_{h^*_t}(W).\]

Moreover,  these  extrema  can be attained simultaneously by choosing any  specialization matrix $S$  s.t. for any $Y \subseteq X$,

\begin{enumerate}
    \item  if $ Y \cap W^c \neq \emptyset$, then $S(Y, Y \cap W^c)=1$;
    \item  if $ Y \cap W^c = \emptyset$, then $S(Y, Y )=1$.
\end{enumerate}

\end{lemma}

\begin{proof}
The proof is immediate from the definition of specialization. 
\end{proof}

\begin{proposition}\label{prop:collapse higher uncertainty}
For sender $A$, given $h^*$ the best  choice of message $t_0 \in \mathcal{M}$ and resulting expected payoff
are  indicated  in the following table. 

\begin{table}[h]
    \centering
    {\small
    \begin{tabular}{l|l|l}
    \textbf{approach} & \textbf{best strategy} & \textbf{payoff}\\
    \hline
        \textbf{robust} & $t_0 \in \arg\max_{t \in \mathcal{M}} \min_{S \in \mathsf{Matr}(X) }  \bel_{h^*_t\cdot S}(W_A)   
 $ & $\max_{t \in \mathcal{M}} \bel_{h^*_t}(W_A)$ \\
 & $= \arg\max_{t \in \mathcal{M}} \bel_{h^*_t}(W_A)$ & \\
         \textbf{pignistic}& $t_0 \in \arg\max_{t \in \mathcal{M}} \min_{S \in \mathsf{Matr}(X) }  \mathrm{bet}_P({h^*_t\cdot S})(W_A)$ & $ \max_{t \in \mathcal{M}} \bel_{h^*_t}(W_A)$ \\ & $  =\arg\max_{t \in \mathcal{M}} \bel_{h^*_t}(W_A)$ & \\
         \textbf{optimistic} & $t_0 \in \arg\max_{t \in \mathcal{M}} \min_{S \in \mathsf{Matr}(X) }  \pl_{h^*_t\cdot S}(W_A)$ & $ \max_{t \in \mathcal{M}} \bel_{h^*_t }(W_A)$ \\
         & $=  \arg\max_{t \in \mathcal{M}} \bel_{h^*_t}(W_A)$ & \\
    \end{tabular}
    }
    \label{tab:placeholder}
\end{table}
Thus, the sender can achieve  the guaranteed payoff $\max_{t \in \mathcal{M}} \bel_{h^*_t}(W_A)$ by adapting the best strategy under the robust approach. 
\end{proposition}
\begin{proof}
The proof is an  immediate consequence of  the discussion in Section \ref{ssec:game analysis} and Lemma \ref{lem:robust higher-level}. 
\end{proof}

The  lemma above implies that  if $A$ adopts a robust approach to the higher order uncertainty regarding the mass function, then the best strategies for $A$ under all three (robust, pignistic, and optimistic) approaches
to the lower order uncertainty collapse to the same strategy, and this is the case also concerning other approaches beyond the three considered in this paper due to the fact that by Lemma \ref{lemma: mu is in between} and \ref{lem:robust higher-level}, the strategies do not depend on the specialization matrix. 

Let $\Sigma^{h}_{best}$ denote the set of the best strategies for $A$ as described in the table above.  Another consequence of Lemma \ref{lem:robust higher-level} is 

\begin{corollary}
If functions $h_1$ and $h_2$ encode the information of senders  $A_1$ and $A_2$  have regarding receiver's priors, and 
${h_1}^*_t \leq {h_2}^*_t$ for all $t \in \mathcal{M}$, then  $A_1$'s guaranteed payoff is higher than $A_2$'s under all three approaches to uncertainty in $g^*_t$. 
\end{corollary}
 The above corollary  matches the intuition that having more specific information  can ensure a higher payoff\footnote{This depends on our assumption that all the information senders have regarding the receiver's prior is faithful.}.

\begin{remark}
The best strategy analysis under the pignistic approach  is similar to the case of cheap talk games in which the sender has Knightian uncertainty \cite{stauber2011knightian} regarding 
the receiver's distribution,  with $B$'s true prior being $\mathrm{bet}_P(g^*_t)$,  and the  set of distributions considered possible by $A$ being  $\{\mathrm{bet}_P(m) \mid m \leq h^*_t\}$. While the Knightian uncertainty in cheap talk games has been studied under the assumption that the  set of distributions considered possible by the sender is arbitrary, the present framework allows for a more structured representation of  uncertainty on the part of the sender. 
\end{remark}

\begin{remark}
 Comparing the table in Lemma \ref{prop:collapse higher uncertainty} with the best strategies discussed in Section \ref{ssec:game analysis}, for the pignistic and optimistic  attitudes, the case concerning the higher order uncertainty does not collapse onto the case in which $g^*_t$ is common knowledge even when $h^*_t=g^*_t$. Specifically, $A$ can  receive a greater expected payoff when $A$ {\em knows} $g^*_t$, rather than when $A$ has an  accurate estimate about it. This matches the intuition that knowing $B$'s prior gives $A$ more advantage than merely estimating it (without being sure it is exact). 
\end{remark}

\begin{remark}
If  $h^*$ is common knowledge, then $B$ knows that any message $B$ receives is the best choice for $A$ in that scenario. Then,    $\bel_{G}(\Sigma^h_{best})=1$.  However, in many real-life scenarios, players are not fully rational and this condition may not hold.
\end{remark}


\subsection{When the sender has uncertainty about the discounting factor}\label{ssec:uncertain discounting factor}
In many cases,  the sender $A$ is unsure about which  discounting factor the receiver  $B$ may use. We consider a case in which  $A$ only knows that  $B$'s discounting factor $\alpha$ is greater than $\alpha_1$ for some $0 < \alpha_1 <1$. $B$'s best strategies remain the same as discussed in Section \ref{ssec:discounting} with the discount factor $\alpha$. However,  $A$'s strategy changes as $A$ only has a lower bound on  $\alpha$. We show that, 
if $A$ adopts a robust approach to this higher order uncertainty about $\alpha$, then 
$A$'s best strategy under any approach to the lower order uncertainty represented by $g^*_t$
 is the same as $A$'s best strategy when $A$  knows the discount factor to be $\alpha_1$ under the same approach.

Suppose $W_A \notin \{X, \emptyset\}$. A message $t \in \mathcal{M}$ is said to be {\em effective} for $A$ under an approach $Y \in \{P, R, O\}$ if it satisfies the corresponding condition in the following table.

\begin{center}
  \begin{tabular}{c|c}
   \textbf{approach} & \textbf{condition} \\
   \hline
   pignistic  & $\mathrm{bet}_P(g^*_t)(W_A) - \mathrm{bet}_P\big(g|_{\mathcal{P}(X)}\big)(W_A) \geq 0$ \\[2pt]
   robust     & $\bel_{g^*_t}(W_A) - \bel_{g|_{\mathcal{P}(X)}}(W_A) \geq 0$ \\[2pt]
   optimistic & $\pl_{g^*_t}(W_A) - \pl_{g|_{\mathcal{P}(X)}}(W_A) \geq 0$ \\
  \end{tabular}
\end{center}

 It immediately follows from the definition that  an effective message either increases $A$'s  expected payoff  or keeps it constant compared to  $B$'s initial prior $g$. 
We now claim that, for any effective message,  $A$'s payoff either remains constant or increases with an increase  in the discount factor. That is, the higher the discount factor is, i.e.~the more trusted the message is, the higher its effectiveness (given it is effective in the first place). Let  

\[
g^*_t= (g \oplus G^*_t)\big|_{\mathcal{P}(X)} \quad \text{and} \quad g^\alpha_t= (g \oplus G^{\alpha}_t)\big|_{\mathcal{P}(X)}
\]

and 
\[
k_t= \text{conflict}(g, G^*_t ) \quad \text{and} \quad k^\alpha_t= \text{conflict}(g, G^\alpha_t ).
\]
By definition of discounting and conflict, $ k^\alpha_t = \alpha k_t$.

\begin{proposition}\label{prop:discounting-scaling}
For any message $t \in \mathcal{M}$, any $\alpha \in [0, 1]$, and any $Y \subseteq X$,
\[
g^\alpha_t(Y) - g\big|_{\mathcal{P}(X)}(Y) =
\frac{\alpha (1 - k_t)}{1 - \alpha k_t}\, \Big(g^*_t(Y) - g\big|_{\mathcal{P}(X)}(Y)\Big),
\]
where the ratio $\frac{\alpha(1 - k_t)}{1 - \alpha k_t}$ is understood as $0$ when $k_t = 1$ (or $c_t = 1$).
\end{proposition}

\begin{proof}
If $c_t = 1$ or $k_t = 1$, then $g^*_t = g\big|_{\mathcal{P}(X)}$ and (for $\alpha < 1$, since $G^\alpha_t$ assigns mass $1 - \alpha$ to $\Omega := X \times \mathcal{P}(X)$ and every other focal element of $G^\alpha_t$ conflicts completely with $g$) $g^\alpha_t = g\big|_{\mathcal{P}(X)}$ as well, so both sides equal $0$.

Assume now that $c_t < 1$ and $k_t < 1$ (so $1 - \alpha k_t > 0$ for all $\alpha \in [0,1]$). For any non-empty $\mathcal{Z} \subsetneq \Omega$, isolating the term $\mathcal{Z}_2 = \Omega$ in Dempster's combination rule gives
\[
(g \oplus G^\alpha_t)(\mathcal{Z})
= \sum_{\substack{\mathcal{Z}_1 \cap \mathcal{Z}_2 = \mathcal{Z} \\ \mathcal{Z}_2 \neq \Omega}} \frac{g(\mathcal{Z}_1)\, G^\alpha_t(\mathcal{Z}_2)}{1 - k^\alpha_t}
+ \frac{g(\mathcal{Z})\, G^\alpha_t(\Omega)}{1 - k^\alpha_t}.
\]
Substituting the definition of $G^\alpha_t$ and $k^\alpha_t = \alpha k_t$ yields
\begin{align*}
(g \oplus G^\alpha_t)(\mathcal{Z})
&= \sum_{\substack{\mathcal{Z}_1 \cap \mathcal{Z}_2 = \mathcal{Z} \\ \mathcal{Z}_2 \neq \Omega}} \frac{\alpha\, g(\mathcal{Z}_1)\, G^*_t(\mathcal{Z}_2)}{1 - \alpha k_t}
+ \frac{\alpha\, g(\mathcal{Z})\, G^*_t(\Omega)}{1 - \alpha k_t}
+ \frac{(1 - \alpha)\, g(\mathcal{Z})}{1 - \alpha k_t} \\
&= \sum_{\mathcal{Z}_1 \cap \mathcal{Z}_2 = \mathcal{Z}} \frac{\alpha\, g(\mathcal{Z}_1)\, G^*_t(\mathcal{Z}_2)}{1 - \alpha k_t}
+ \frac{(1 - \alpha)\, g(\mathcal{Z})}{1 - \alpha k_t} \\
&= \frac{\alpha(1 - k_t)}{1 - \alpha k_t}\, (g \oplus G^*_t)(\mathcal{Z}) + \frac{1 - \alpha}{1 - \alpha k_t}\, g(\mathcal{Z}).
\end{align*}
Multiplying through by $1 - \alpha k_t$ and subtracting $(1 - \alpha k_t)\, g(\mathcal{Z})$ from both sides gives
\[
(1 - \alpha k_t)\big((g \oplus G^\alpha_t)(\mathcal{Z}) - g(\mathcal{Z})\big)
= \alpha(1 - k_t)\big((g \oplus G^*_t)(\mathcal{Z}) - g(\mathcal{Z})\big),
\]
and hence
\[
(g \oplus G^\alpha_t)(\mathcal{Z}) - g(\mathcal{Z})
= \frac{\alpha(1 - k_t)}{1 - \alpha k_t}\, \big((g \oplus G^*_t)(\mathcal{Z}) - g(\mathcal{Z})\big)
\]
for every $\mathcal{Z} \subsetneq \Omega$. Since $\sum_{\mathcal{Z} \subseteq \Omega} m(\mathcal{Z}) = 1$ for every mass function $m \in \mathsf{DS}(\Omega)$, summing both sides over $\mathcal{Z} \subsetneq \Omega$ shows that the same identity holds for $\mathcal{Z} = \Omega$ as well. Marginalizing both sides to $\mathcal{P}(X)$ completes the proof for all $Y \subseteq X$.
\end{proof}

Since $\mathrm{bet}_P(m)(W_A)$, $\bel_m(W_A)$, and $\pl_m(W_A)$ are linear functionals of $m \in \mathsf{DS}(X)$, Lemma~\ref{prop:discounting-scaling} implies that for each criterion $V \in \{\mathrm{bet}_P(\cdot)(W_A), \bel_{(\cdot)}(W_A), \pl_{(\cdot)}(W_A)\}$,
\[
V(g^\alpha_t) - V\big(g|_{\mathcal{P}(X)}\big) = \frac{\alpha(1 - k_t)}{1 - \alpha k_t}\, \Big(V(g^*_t) - V\big(g|_{\mathcal{P}(X)}\big)\Big).
\]
Since $\alpha \mapsto \frac{\alpha(1 - k_t)}{1 - \alpha k_t}$ is monotonically non-decreasing on $[0, 1]$ (and strictly increasing whenever $k_t < 1$), any effective message remains effective under discounting, and its persuasive gain increases monotonically with the credibility weight $\alpha$.

\begin{corollary}
If a  message $t$ is effective, then $A$'s payoff for  sending  $t$  increases when the discount factor applied to $t$ increases. \footnote{We can provide a similar result for countereffective messages stating that the adverse effect of countereffective messages decreases  with the decrease in discount factor.}
\end{corollary}

Thus, when $A$ only knows the upper bound $\alpha_1$ of the discount factor of the receiver, then in the worst-case (i.e.~robust approach to deal with higher-order uncertainty) $A$  should proceed as if $\alpha_1$ was the discount factor as this is the worst possibility for $A$, assuming the existence of some effective message.

\subsection{When the sender's approximation is unfaithful}

So far, we have focused on cases in which $A$ has knowledge  about $B$’s prior, i.e.~the true prior of $B$ is consistent with $A$'s knowledge. In many situations, however, $A$’s information about $B$’s prior may be false. Conversely, $B$ might have certain (true or false) beliefs regarding  $A$'s belief about   $B$'s prior, leading $B$ to update $B$'s prior based on such beliefs. Such mismatches give rise to a variety of possible situations, depending on the specific hierarchy of beliefs that $A$ and $B$ hold about one another. In this section, we examine some of these scenarios.

\begin{example}[Double bluff]
Consider a two player multi-round  card game with states 
 $X=\{p_1, p_2\}$, where $p_1$ represents player $A$ (who sees $A$'s own cards) having good cards, and  $p_2$  player $A$  not having good cards. Let the set of possible messages be $\mathcal{M}=\{p_1, p_2\}$; that is, $A$ can claim whether  their cards are good. In a  round, $B$ wins   if they guess whether the cards are good or not  and   $A$ wins if $A$ manages to deceive   $B$. We do not assume that players try to win each round since they may use strategies which span over multiple rounds.

 Consider a particular round  of such a game\footnote{We model a single round of such a game here. Studying the full multi-round games of this kind would be  an interesting research direction for the future.} in which $p_2$ is the true state (i.e., $A$ does not have good cards) and  wants to convince $B$ of $p_1$. Let $g$ be the mass function describing $B$'s prior towards the true state and $A$'s goal for this round
\[
g(\{(p_1, \{p_1\})\}) = 0.3\, \quad g(\{(p_1, \{p_2\})\}) = 0.2,\]
\[
\quad g(\{(p_2, \{p_2\})\}) = 0.1, \quad g(\{(p_2, \{p_1\})\}) = 0.4. 
\]
That is, $B$ assigns mass (confidence) $0.1$ to the scenario in which the true state is  $p_1$ and  $A$ wants to convince $B$  that the true  state  is $p_1$\footnote{Note that player $A$  would lose that round in such scenario. However, they may tell the truth in some  rounds to gain $B$'s trust.}, and so on. 

Moreover, we assume that $B$ believes that $A$'s strategy is to claim what $A$ wants to convince $B$ of (i.e.~tell the truth when it matches their aim and bluff otherwise). This is represented by $G(\{\sigma_0\})=1$, where $\sigma_0$ is the following strategy:
\[
\sigma_0(p_1, \{p_1\})= p_1, \quad \sigma_0(p_2, \{p_1\})= p_1, \quad \sigma_0(p_2, \{p_2\})= p_2, \quad \sigma_0(p_1, \{p_2\})= p_2. 
\]

If $A$ has this information about $B$, $A$'s best strategy  is to claim $p_2$. Indeed, if $A$ claims $p_2$, then, following $\sigma_0$,  $B$  believes that either the scenario $(p_2, \{p_2\})$ (the true state is $p_2$ and $A$'s aim is to convince $B$ of $p_2$) or the scenario $(p_1, \{p_2\})$ (the true state is $p_1$ and $A$'s aim is to convince $B$ of $p_2$) is the case. Given $B$'s prior $g$, $B$'s updated prior after receiving message $p_2$ is $g^*_t$, which assigns mass $0.667$ to $\{p_1\}$ and mass $0.333$ to $\{p_2\}$. This would ensure $A$ a payoff of $0.667$ and $B$ a payoff of $0.333$ under all three approaches of $A$ to uncertainty represented by $g^*_t$. Intuitively, this can be  seen as $A$ using the strategy of double bluffing, where $A$ claims $p_2$, knowing well that $B$ will not believe it (i.e.~assign less mass (confidence) to $p_2$) when it is claimed. 
\end{example}

\begin{example}[King David's story]\label{ex:king-david}
In \cite{halpern2003david}, the historian Baruch Halpern puts forward a sophisticated and unorthodox analysis of the Biblical story of King David as related in 1 Samuel, 2 Samuel, and the opening of 1 Kings. According to Halpern, one of the main goals of the author is to convince the reader of the legitimacy of the royal line of King Solomon--something that Halpern calls into question. To do this, the author has to persuade the reader that David was loyal to his predecessor Saul, of whose death he is innocent, and that Solomon is his legitimate son and heir. The crux of this story, rich in subtle narrative and psychological devices, is the episode in which David seduces Solomon's mother Bathsheba and arranges for her husband, Uriah, to be killed. The author ostensibly sacrifices David's hitherto carefully cultivated good reputation by imputing to him various ignoble deeds and piling on incriminating detail which could have been suppressed, thereby creating the impression of complete honesty and so blinding the reader to the facts that are actually being concealed, namely that Solomon is the son of Uriah.  

Let us now formalize and analyze a very simplified version of this story.

Let $\Prop = \{p_1, p_2, p_3\}$, with:

{{

$p_1$: David is innocent of the murder of Saul.

$p_2$: David's behavior in the episode involving Bathsheba/birth of Solomon was befitting for a king.

$p_3$: Solomon is the son of David.
\par
}}

Let $X = 2^{\Prop}$ be the set of possible states. Assume that the true state is $x_0 = \emptyset$ and $W_A = \val{p_3}$ is the narrator $A$'s winning set. That is, none of the propositions above are true and the narrator's goal is to convince the audience ($B$) that Solomon is the legitimate heir to David by birth. 

Let $B$'s prior joint belief regarding $x_0$ and $W_A$ be given by the following mass function $g$.

\[
g(\{(\emptyset, \val{p_3})\}) = 0.9,
\quad g(\{(\{p_3\},\val{p_3})\}) = 0.09, 
\]
\[
\quad g(\{(\{p_3\}, \val{p_1 \wedge p_2})\}) = 0.01. 
\]

That is, the audience is very skeptical, since it assigns mass (confidence) $0.9$ to the scenario that none of the above propositions are true and the narrator's goal is to convince the audience that Solomon is the legitimate heir to David by birth, and so on. 

Let us assume that $B$ believes that $A$ uses the strategy with a penalty for lying described in Example~\ref{ex:Tiglath Pileser with penalty when caught lying}, but does not know which propositions $A$ believes $B$ knows.\footnote{This is different from Example~\ref{ex:Tiglath Pileser with penalty when caught lying}, where some propositions are common knowledge between agents.} 
Thus, $G(\Sigma^{TP}) = 1$, where $\Sigma^{TP} = \{\sigma^{TP}(\Prop_1) \mid \Prop_1 \subseteq \Prop\}$, while $A$ knows the priors $g$ and $G$ of $B$. 

Under these assumptions, declaring $t = \{p_1, p_3\}$ is an optimal choice for $A$. Indeed, this choice ensures that $(g \oplus G^*_t)$ only assigns non-zero mass to pairs $(x,W)$ with $W = \val{p_1 \wedge p_2}$. This is because $B$ believes that $A$ is using a strategy in $\Sigma^{TP}$, hence $p_1 \in t$ implies that $p_1$ is either true or is one of the propositions of which $A$ wants to convince $B$. 
As $B$ knows that $p_1$ is false, then
$B$ concludes that $p_1$ must be one of the propositions of which $A$ wants to convince $B$. 
Hence, given the prior $g$, the only tuple which is not ruled out by $B$ is $(\{p_3\}, \val{p_1 \wedge p_2})$. Consequently, we get $g^*_t(\{\{p_3\}\}) = 1$. Hence, $A$ can get a payoff $1$ with this strategy while $B$ assigns probability $0$ to the true state $\emptyset$ (receiving payoff $-\infty$).

By deliberately lying about $p_1$,
while knowing that this lie will be caught and not believed, the narrator $A$ misleads the audience into believing that $A$'s goal is to convince $B$ of David's innocence and fitness as a king. This allows $A$ to sneak in the lie regarding Solomon's legitimacy as heir to David. 

On the other hand, if we change $G$ slightly as follows: 

\[
G(\Sigma^{TP}) = 0.9, \quad G(\mathsf{Strat}_A) = 0.1,
\]
i.e.~we assume that the audience allows for a small possibility that the narrator may be using some strategy outside of $\Sigma^{TP}$, then the mass function $g^*_t$ associated with $t = \{p_1, p_3\}$ assigns mass $0.174$ to $\{\{p_3\}\}$, and the remaining mass $0.826$ to $\{\emptyset\}$. This ensures a payoff of $0.174$ to $A$, while $B$ assigns probability $0.826$ to the true state $\emptyset$ (receiving payoff $\log(0.826)$). 
Intuitively, this is because the small skepticism regarding $A$'s strategy being in $\Sigma^{TP}$ leads $B$ to have beliefs more in line with $B$'s prior $g$, which in this example has a strong bias towards $\emptyset$ being the true state.

Finally, let us consider a variation of the above scenario in which $B$ knows that $A$ knows that $B$ does not know whether $p_2$ is true. That is, 
\[
G({\Sigma^{TP}}') = 1
\]
where ${\Sigma^{TP}}' = \{\sigma^{TP}(\Prop_1) \mid \Prop_1 \subseteq \Prop,\; p_2 \notin \Prop_1\}$. In this case, if $t = \{p_1, p_3\}$ then $A$'s strategy cannot be in ${\Sigma^{TP}}'$. Indeed, from $B$'s prior $g$, $B$ knows that $A$'s winning set is either $\val{p_3}$ or $\val{p_1 \wedge p_2}$. If it is $\val{p_1 \wedge p_2}$, then since $p_2 \notin \{p_1, p_3\}$ and $p_2 \notin \Prop_1$, $A$'s strategy cannot be from ${\Sigma^{TP}}'$, for if it was, then $A$ would have claimed $p_2$. Then, $A$'s winning set must be $\val{p_3}$, and hence, given prior $g$, the only possible true states are either $\emptyset$ or $\{p_3\}$. In either of these cases, $A$ would not claim $p_1$ if $A$ was following some strategy from ${\Sigma^{TP}}'$. Therefore, $g$ and $G^*_t$ are contradictory, i.e.~$\mathrm{conflict}(g, G^*_t) = 1$. Consequently, $g^*_t = g\big|_{\mathcal{P}(X)}$. Hence, $A$'s payoff is $0.1$ while $B$ assigns probability $0.9$ to the true state $\emptyset$ (receiving payoff $\log(0.9)$) in this scenario. 
Here, $B$ knowing what $A$ must have known not to be common knowledge reveals to $B$ that $A$'s strategy is not in ${\Sigma^{TP}}'$, leading $B$ to fully revert to their original prior. 
\end{example}

\section{Related work}\label{sec:related work}

This paper contributes to three streams of economic literature: strategic information transmission, strategic decision-making under ambiguity, and imprecise probability theory.

Classic models of cheap talk and Bayesian persuasion evaluate information transmission assuming common, strictly additive prior beliefs \cite{spence1978job, crawford1982strategic, green2007two, farrell1996cheap, kamenica2011bayesian}, including settings with transparent (state-independent) sender preferences over receiver beliefs \cite{lipnowski2020cheap}. Extensions relax this framework by introducing prior disagreements, bounded rationality, or non-Bayesian/misspecified updating \cite{morgan2003analysis, ALONSO2016672, eliaz2020model, lipnowski2022persuasion, de2022non}. The non-additive model developed here introduces a distinct source of communication friction: agents may differ in how they resolve ambiguity and may themselves be uncertain about how other agents resolve it.

Strategic decision-making under ambiguity traditionally relies on maxmin expected utility or Choquet capacities \cite{gilboa1989maxmin, schmeidler1989subjective}. Recent applications extend these frameworks to mechanism design and persuasion games with multiple priors \cite{bose2014mechanism, kellner2018endogenous, beauchene2019ambiguous, hedlund2021persuasion, hu2021robust, dworczak2022preparing}. Several of these contributions \cite{bose2014mechanism, beauchene2019ambiguous, kellner2018endogenous, hu2021robust, dworczak2022preparing} perform the formal analysis only of the sender strategies that are robust to uncertainty about the probabilistic prior governing the receiver's behavior. Rather than evaluating expected payoffs across a closed set of probability measures, Dempster--Shafer theory provides an explicit parameterization via Dempster--Shafer mass functions and specialization matrices, capturing how evidence coarseness directly dictates communication precision.

Belief functions offer a formal apparatus to distinguish epistemic ignorance from risk, relaxing the additive probability constraints of standard decision theory \cite{dempster1967upper, shafer1976mathematical, smets2002decision}. Whereas multiple-prior models in economics typically update the set of compatible priors via prior-by-prior (Generalized Bayes) conditioning \cite{fagin1991new, pires2002rule, epstein2003recursive} and resolve ambiguity through maxmin or Choquet optimization, we follow the Transferable Belief Model \cite{smets1994transferable, smets2002decision} in separating evidential combination (via Dempster's rule) from decision-level specialization, allowing heterogeneous receiver attitudes to be parameterized within a single belief structure. Introducing Dempster--Shafer mass functions into strategic sender--receiver games thus provides a tractable framework to evaluate information disclosure, credibility discounting, and strategic misrepresentation under imprecise priors.

\section{Conclusions}\label{sec:conclusions}
In this paper, we introduce a generalization of classical cheap talk games in which the priors of the sender and receiver are modeled as Dempster-Shafer mass functions rather than probability distributions. We analyze both the common-prior and asymmetric-prior settings and characterize the optimal strategies of players under different attitudes toward uncertainty induced by Dempster-Shafer priors. The framework allows communication to depend not only on beliefs about states but also on ambiguity regarding those beliefs. The examples demonstrate that the model captures communication environments with partial evidence, coarse observations, and ambiguous state descriptions that cannot be naturally represented in standard probabilistic cheap talk models \cite{crawford1982strategic}. Overall, the present paper establishes a foundation for studying strategic communication when uncertainty is represented by sets of beliefs rather than precise probabilities, thereby extending cheap talk theory to ambiguous information environments.

There are several natural directions for future research. The first concerns the computational complexity of optimal strategy computation and the existence of different types of equilibria under Dempster-Shafer priors, particularly in the light of recent algorithmic results for cheap talk and Bayesian persuasion \cite{babichenko2023algorithmic, dughmi2016algorithmic}. A second direction is the generalization of the present framework to repeated or multi-stage communication, relating it to frameworks such as long cheap talk, dynamic cheap talk, and sequential persuasion models \cite{aumann2003long, saritacs2020dynamic, li2021sequential}. A third question concerns the investigation of the space of belief aggregation rules: Dempster's rule considered here is only one among several possible combination rules in evidence theory \cite{osti_800792}, and alternative rules may generate different optimal strategies and equilibria.

Strategic communication and persuasion are active areas of study in multi‑agent artificial intelligence, where autonomous agents engage in information‑rich interactions that involve deception, trust, and influence, besides coordination \cite{curvo2025traitors,hagendorff2024deception,meta2022human}. Formal frameworks for belief formation and evidence aggregation, such as the Dempster-Shafer approach studied here, may provide normative benchmarks for analyzing how agents exchange and respond to ambiguous information and maintain credibility in such strategic settings \cite{subagdja2019coordination}.

\paragraph{Acknowledgment.} This work has been supported by the NWO grant KIVI.2019.001, the EU Horizon 2020 research and innovation programme under the Marie Skłodowska-Curie grant agreement No.~101007627, 
the EU Horizon Europe research and innovation programme under the Marie Skłodowska-Curie
Staff Exchanges action, grant agreement No.~101299559, 
the Operational Programme Jan \'{A}mos Komenský (reg.\ CZ.02.01.01/00/23\_025/0008724).

\bibliography{ref}
\bibliographystyle{plain}
\end{document}